\pdfoutput=1
\documentclass[journal]{IEEEtran}

\usepackage[T1]{fontenc}
\usepackage{newtxtext,newtxmath}
\usepackage{amsmath}
\usepackage{graphicx}
\usepackage{booktabs}
\usepackage{array}
\usepackage{multirow}
\usepackage{xcolor}
\usepackage{microtype}
\usepackage{placeins}
\PassOptionsToPackage{hyphens}{url}\usepackage[hidelinks,pdftitle={RAN/Edge-AI Shared Silicon: PHY Co-Design for the 6G O-RAN AAL},pdfauthor={Hao Xu, Raymond Knopp, Luhan Wang, Chih-Lin I}]{hyperref}\makeatletter\g@addto@macro\UrlBreaks{\do\:\do\/\do\-\do\_\do\.\do\=\do\&\do\?}\makeatother\Urlmuskip=0mu plus 3mu\relax\mathchardef\UrlBreakPenalty=100\mathchardef\UrlBigBreakPenalty=100
\usepackage{cite}
\usepackage{pdfpages}

\providecommand{\IEEEmembership}[1]{\textit{#1}}

\title{RAN/Edge-AI Shared Silicon:\\ PHY Co-Design for the 6G O-RAN AAL}

\author{Hao~Xu,~\IEEEmembership{Member,~IEEE,}
Raymond~Knopp,~\IEEEmembership{Fellow,~IEEE,}
Luhan~Wang,~\IEEEmembership{Member,~IEEE,}
and~Chih-Lin~I,~\IEEEmembership{Life~Fellow,~IEEE}%
\thanks{This work was supported in part by the National Key Research and Development Program of China under Grant~2024YFE0200300, the Shanghai Magnolia Talent Plan, the Shanghai Pujiang Program under Grant~24PJA133, the Shanghai Sailing Program under Grant~24YF2749400 and the Fundamental Research Funds for the Central Universities under Grant~22120260518.}%
\thanks{Hao Xu is with the College of Electronic and Information Engineering and the Shanghai Institute of Intelligent Science and Technology, Tongji University, Shanghai 201804, China (e-mail: \texttt{hxu@tongji.edu.cn}).}%
\thanks{Raymond Knopp is with the Communication Systems Department, EURECOM, 06410 Biot (Sophia Antipolis), France (e-mail: \texttt{knopp@eurecom.fr}).}%
\thanks{Luhan Wang is with the School of Information and Communication Engineering, the Beijing Laboratory of Advanced Information Networks, and the Beijing Key Laboratory of Network System Architecture and Convergence, Beijing University of Posts and Telecommunications, Beijing 100876, China (e-mail: \texttt{wluhan@bupt.edu.cn}).}%
\thanks{Chih-Lin I is with the China Mobile Research Institute, Beijing 100053, China (e-mail: \texttt{icl@chinamobile.com}).}%
\thanks{Code and data are available in the \href{https://github.com/Tongji708A/ran-edge-ai-shared-silicon}{\emph{ran-edge-ai-shared-silicon}} repository on GitHub.}}

\ifdefined\IEEEaftertitletext\IEEEaftertitletext{\vspace{-1\baselineskip}}\fi
\AddToHook{shipout/background}{%
  \ifnum\value{page}=1\relax
    \put(0.5\paperwidth,\dimexpr-\paperheight+0.34in\relax){%
      \makebox[0pt][c]{\scriptsize\rmfamily This work has been submitted to the IEEE for possible publication. Copyright may be transferred without notice, after which this version may no longer be accessible.}%
    }%
  \fi
}
\begin{document}
\maketitle

\begin{abstract}
Sharing base-station silicon between radio processing and edge inference requires more than fast kernels. Accelerator completion, resource availability and decision validity impose distinct timing constraints. We study the information an acceleration interface should provide when a receiver lends a core to an inference task. Our analysis combines measurements across five receiver partitions on three testbeds with processor simulations. After decoder offload, the host spent almost as long preparing the input as it did waiting for the decoder. We ran two RISC-V implementations of the OpenAirInterface decoder on separate SpacemiT K3 boards. On both boards, changing the decoding schedule and memory layout reversed the ranking of the two core types. The receiver sustained one verified output per slot in a 40-megahertz replay at a mean input power of 14.86 watts. In a separate 20-megahertz replay, checking input age at delivery prevented stale use. Under moderate load, our runtime also checked age before dispatch. It spent 59.6\% less time on inference than filtering expired outputs at delivery alone and delivered 12.0\% fewer valid decisions. For sixth-generation base stations, we propose four extensions to the open radio access network acceleration abstraction layer. They cover capability discovery, bounded admission, buffer ownership and decision freshness.
\end{abstract}


\section{Introduction}\label{sec:intro}

As 6G Open RAN (O-RAN) and AI-native RAN bring radio processing and inference onto shared silicon~\cite{chen25oranrole,3gpp38960,airan26arch,kundu26airan}, meeting submillisecond radio deadlines is only half of the scheduling problem. In \emph{AI for RAN}, neural receivers and applications for distributed units (dApps) may need to act within one $500~\mu$s slot~\cite{doro22dapps,lacava25dapps,ngrgDapps2026,3gpp38843}. For \emph{RAN for AI}, the base station hosts edge inference alongside the radio workload~\cite{oranWg1Ccin,oranWg6O2,villa25x5g}. The physical layer (PHY) and edge applications share local memory and processing time within a tight site power budget.

A pipelined receiver verifies one payload while its front end processes the next. It can sustain one output per slot even when a single payload spends nearly two slots in the pipeline. The output timestamp tells the scheduler little about when a core and its buffers will be free for inference. Meanwhile, the observation on which a dApp acts continues to age.

In the RISC-V port of OpenAirInterface (OAI), the decoder runs on the programmable cores of SpacemiT K3~\cite{knopp2026chengdu}. A dApp can borrow one of these cores between radio jobs. With look-aside offload to a fixed-function forward error correction (FEC) unit, the host still processes the upper physical layer (High-PHY) symbols and prepares the decoder input~\cite{intelXeon6Brief,dpdkVrb2,beurdouche2026dense}.

Dense Intel and AMD deployments spread the cost of a server over several base-station distributed units (gNB-DUs)~\cite{beurdouche2026dense}. The Chengdu estimates approach the power per unit of compact boards under the assumed server occupancy~\cite[slide~7]{knopp2026chengdu}. A small site may have too few cells to share a discrete graphics processing unit (GPU) efficiently. Even on a compact board, the OAI baseline left on-chip matrix units idle~\cite{knopp2026chengdu}.

O-RAN Working Group~6 (WG6) defines an Acceleration Abstraction Layer (AAL) through which hosts submit work to different engines~\cite{oranWg1Arch,oranAalGanp,polese23understanding}. Two engines may support the same operation yet differ in which buffers they can read. When a dApp shares a core with the receiver, the scheduler also needs to know when that core will be free. We use measurements on current New Radio receivers to identify what a 6G base station would need from this interface.

Agora and vectorized decoders reduce host processing time~\cite{ding2020agora,xu2019avx512,qi2026decodex}. NVIDIA Aerial cuPHY, X5G and recent coupled Arm and GPU designs use programmable GPUs for virtualized RAN processing~\cite{nvidiaCuphy26_2,villa25x5g,beurdouche2026armgpu}. The Ara studies~\cite{cavalcante2020ara,perotti2024ara2} examine vector datapath design. Work on baseband processors and radio kernels extends this analysis to signal processing and decoding~\cite{jiang2025uvp,wang2026harld,cai2027accelerating}.

Prior studies benchmark payload decoding~\cite{qi2026decodex,wang2026harld} and real-time dApp control~\cite{doro22dapps,lacava25dapps,ngrgDapps2026} separately. Sharing silicon couples radio slot deadlines with observation-to-action validity. A dApp shall release borrowed cores in time for the PHY and deliver decisions before observations expire.

\begin{figure*}[t]
\centering
\begin{minipage}{\linewidth}\footnotesize
\textbf{Reading the five paths.} P1--P5 are the partitions, T1--T7 the tests. HiPHY denotes upper PHY symbol processing. A central processing unit (CPU) can offload FEC or the fast Fourier transform (FFT).\par
\smallskip\renewcommand{\arraystretch}{1.05}\begin{tabular}{@{}>{\color[HTML]{003366}\bfseries}l@{\quad}>{\raggedright\arraybackslash}p{.934\linewidth}@{}}
P1 & X100 and A100 are K3 cores. Direct memory access (DMA) moves data between low-power double-data-rate memory (LPDDR5) and tightly coupled memory (TCM). The meter reads direct current (DC) input.\\
P5 & The Arm system on module (SOM) separates transmit (TX) and receive (RX) tasks. Hexagon Vector Extensions (HVX) use vector TCM (VTCM). The Hexagon Matrix Extension (HMX) is idle. Open Computing Language (OpenCL) serves the GPU and FastRPC invokes the signal processor.\\
P2 & The O-RAN distributed unit (O-DU) uses Advanced Vector Extensions (AVX) and Advanced Matrix Extensions (AMX). FP16 is 16-bit floating point. Running Average Power Limit (RAPL) counters measure package (Pkg) energy.\\
P3 & The system on chip (SoC) integrates Intel vRAN Boost v2 (VRB2), a fixed accelerator in structured logic (eASIC). Data Plane Development Kit (DPDK) threads poll the queues. The uncore links cores to memory. Local memory (ARAM) holds queues.\\
P4 & The host link is Peripheral Component Interconnect Express (PCIe). Streaming multiprocessors (SMs) access shared memory (SMEM) and graphics memory (GDDR7). Multi-Instance GPU (MIG) partitioning is off. $B$ counts ready requests.\\
\end{tabular}\end{minipage}\par\smallskip
\includegraphics[width=\textwidth]{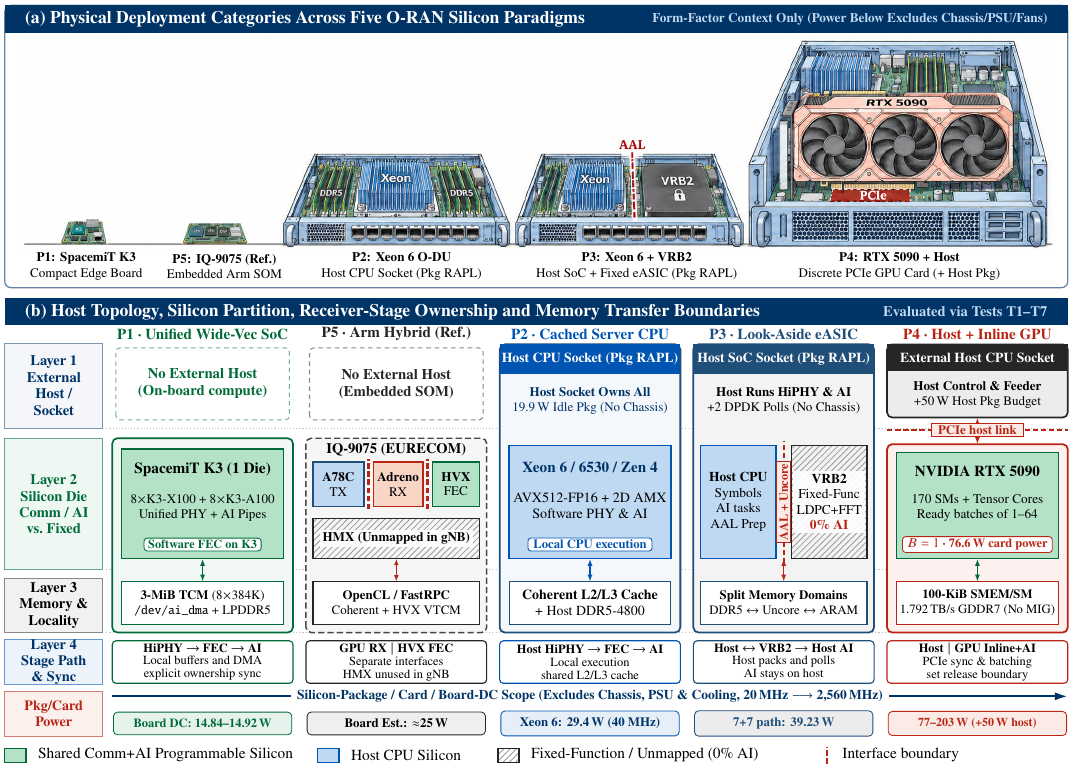}
\caption{Receiver partitions. (a) Hardware form factors. (b) Stage ownership. L2 and L3 are cache levels. DDR5 is host memory. For the 100-MHz P3 path, 7+7 means two FFT batches of seven symbols from one slot. Power excludes chassis, power supply unit (PSU) and cooling. P1 covers 40-MHz reception. P4 assumes $50$~W for the host. P5 is a separate EURECOM reference~\cite{knopp2026chengdu,knopp2026onesummit} with an estimated board budget~\cite[slide~7]{knopp2026chengdu}.}
\label{fig:architecture}
\end{figure*}
This paper makes four main contributions.
\begin{itemize}
\item \textbf{Shared-silicon system model and joint timeliness criteria.} A five-partition model (Fig.~\ref{fig:architecture}) separates payload completion from core release and buffer synchronization across offload designs. Joint metrics couple verified radio goodput with decision freshness under a site power budget.
\item \textbf{Look-aside offload overhead and multicell power crossover.} At 100~MHz, host soft-bit preparation rivals accelerator decoding time. Standalone RISC-V silicon sustains real-time 40-MHz reception below 15~W, whereas GPU pooling lowers per-cell power only above a derived multicell crossover.
\item \textbf{Asymmetric vector PHY co-design and freshness admission.} Locality-aligned decoding and transform scheduling reverse vector-core scaling and isolate radio latency from concurrent inference. A two-stage 20-MHz runtime gates inference on slot deadlines and input age, eliminating stale actions and wasted compute.
\item \textbf{Vector datapath scaling bounds and 6G O-RAN AAL extensions.} Register-transfer level (RTL) sweeps and synthesis show that wider vectors accelerate radio and neural kernels under matched lane and local-memory bandwidth, whereas register switching, bus delay and clock penalties offset isolated extensions. Four O-RAN AAL extensions expose memory locality, bounded release, buffer sequencing and freshness.
\end{itemize}

This paper is organized as follows. Section~\ref{sec:paradigms} formulates the shared-silicon model and timeliness criteria, while Section~\ref{sec:act1} analyzes offload overhead and power crossover. Section~\ref{sec:act2} presents asymmetric vector PHY co-design and freshness admission. Section~\ref{sec:act3} evaluates vector datapath bounds and 6G O-RAN AAL extensions before Section~\ref{sec:conclusion} concludes.

\begin{table*}[t]
\caption{Workloads T1--T7. The First Four Isolate Processing Costs. The Last Three Test Service at Different Bandwidths}
\label{tab:test_matrix}
\centering
\footnotesize
\begin{minipage}{\linewidth}\footnotesize T1 includes minimum mean-square error (MMSE) equalization and a cyclic redundancy check (CRC). T2 uses LDPC base graph~1 (BG1). In T4 and T5, in-phase and quadrature (I/Q) samples form the received signal. T5 caches warm samples and evicts cold ones before timing.\end{minipage}\par\smallskip
\setlength{\tabcolsep}{4pt}
\renewcommand{\arraystretch}{1.13}
\resizebox{\textwidth}{!}{%
\begin{tabular}{@{}l>{\raggedright\arraybackslash}p{.23\textwidth}>{\raggedright\arraybackslash}p{.34\textwidth}>{\raggedright\arraybackslash}p{.34\textwidth}@{}}
\toprule
Test & Workload & Execution boundary & Check or decision\\
\midrule
T1 & FFT, demapping, MMSE, CRC & Seven engines, local calls or GPU round trips & Transform error and CRC agreement\\
T2 & BG1 LDPC decoding and DMA & Single blocks, bursts and two K3 implementations & Correct decoding at equal sweeps, byte-exact DMA\\
T3 & AI and multi-antenna operators & Vector and matrix paths including stated packing & Numerical checks and shape crossover\\
T4 & Neural demapping & Simulated I/Q, K3 pairs and a GPU sweep & Coded errors, early stopping and receiver time\\
\midrule
T5 & \textbf{Sparse 100-MHz Xeon~6 + VRB2} & Four cores, FFT splits, warm or cold I/Q & Receiver tails, nested AAL calls and package power\\
T6 & \textbf{Paced 40-MHz K3} & Connected receiver, separate x86 and GPU tests & Verified output cadence, payload latency and DC input\\
T7 & \textbf{Paced 20-MHz K3 shared runtime} & Memory stress (A), protected replay (B) and policy comparison (C) & PHY misses, resource return, ownership and decision age at delivery\\
\bottomrule
\end{tabular}%
}
\end{table*}

\section{Shared-Silicon Model and Timeliness Criteria}\label{sec:paradigms}

Current O-RAN AAL profiles signal job completion rather than resource release. A decoder interrupt can arrive during host assembly. Synchronization on a reused buffer completes once the producer frees the resource and the consumer reads the intended sequence tag.

\subsection{Receiver Partitions}

The uplink follows New Radio specifications with 30-kHz subcarrier spacing and a normal cyclic prefix. Each uplink slot spans $500~\mu$s and carries 14 orthogonal frequency-division multiplexing (OFDM) symbols. The FFT separates the subcarriers in each symbol. A multiple-input multiple-output (MIMO) equalizer then separates the spatial streams, and the demapper assigns a confidence to each bit.

Rate recovery rearranges these bit confidences into code blocks (CBs). The lifting factor $Z$ expands each entry of the LDPC base graph into a $Z\times Z$ block. The decoder for base graph~1 (BG1) exchanges messages along that graph using sign products and minimum magnitudes. Once the decoder packs its bit decisions, a cyclic redundancy check (CRC) tests the resulting payload over the binary field $\mathrm{GF}(2)$~\cite{etsi38212r19,etsi38214r19}.

Two O-RAN AAL profiles assign this work differently~\cite{oranAalGanp,oranAalFec,oranAalHighPhy}. In look-aside operation the host estimates the channel and equalizes the symbols. It sends physical uplink shared channel (PUSCH) soft bits for decoding via \texttt{AAL\_PUSCH\_FEC}. The underlying DPDK baseband device interface (BBDEV) also accepts separate FFT requests. In the inline profile, \texttt{AAL\_UPLINK\_High-PHY} instead processes the stream on its way to the medium access control layer.

In P1, K3 alternates radio and inference kernels on RISC-V Vector (RVV) cores. Vector registers hold 256 bits on the X100 and 1024 bits on the A100 (Table~S1). Since TCM banks lack cache coherence, software shall control when each core reads a new buffer update. P2 keeps the receiver on host cores sharing coherent caches. In P3, VRB2 returns FFT and FEC results to the host, which retains symbol processing, polling and inference. The fixed unit has no programmable inference path.

P4 streams data through a discrete GPU. When the data start in host memory, the caller pays for transfers and synchronization~\cite{beurdouche2026armgpu}. In P5, the radio unit performs the FFT, Adreno processes received symbols and HVX decodes. OpenCL and the FastRPC remote call interface link the host to those processors.

\subsection{Joint Design Criteria}

\begin{figure*}[t]
\centering
\includegraphics[width=\textwidth]{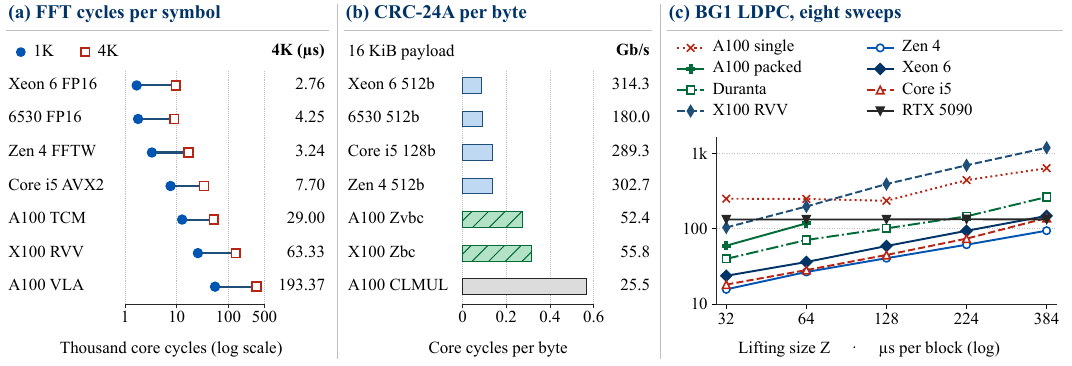}
\caption{T1 and T2. (a) 1K and 4K denote 1,024 and 4,096 points. FFTW names the Fastest Fourier Transform in the West library. VLA means vector-length agnostic and AVX2 is the second AVX version. (b) CRC-24A checks 16~KiB. Zbc and Zvbc support scalar and vector carry-less multiplication (CLMUL). The suffix b gives the bit width. (c) Packed times at lifting sizes $Z=32,64$ are per code block. Duranta denotes the optimized decoder on the second K3.}
\label{fig:cross_phy}
\end{figure*}

\begin{table*}[t]
\caption{Single-Request Medians ($\mu$s) for T1 and T2. Local Calls Use One Core. GPU Times Include Pinned-Memory Transfers}
\label{tab:cross_phy}
\centering
\begin{minipage}{\linewidth}\footnotesize A physical resource block (PRB) groups 12 subcarriers. The symbol tests use 256-point quadrature amplitude modulation (256QAM) and minimum mean-square error (MMSE) equalization. $Z$ is the lifting size and $I$ counts decoder sweeps. Section~S-A gives clock rates, burst sizes and P5 results.\end{minipage}\par\smallskip
\footnotesize
\setlength{\tabcolsep}{7pt}
\renewcommand{\arraystretch}{1.13}
\resizebox{\textwidth}{!}{%
\begin{tabular}{llrrrrrr}
\toprule
& & \multicolumn{2}{c}{14-symbol FFT} & \multicolumn{2}{c}{273 PRBs, 12 data symbols} & \multicolumn{2}{c}{Single BG1 block, $I=8$}\\
\cmidrule(lr){3-4}\cmidrule(lr){5-6}\cmidrule(lr){7-8}
 & Engine & 1K & 4K & 256QAM & $4\times4$ MMSE & $Z=32$ & $Z=384$\\
\midrule
P1 & K3-X100 & $162.49$ & $885.37$ & $383.10$ & $359.36$ & $104.16$ & $1{,}192.39$ \\
 & K3-A100 (TCM) & $96.79$ & $420.14$ & $126.16$ & $192.20$ & $250.99$ & $637.88$ \\
P2 & Core~i5-14400F & $18.40$ & $95.38$ & $48.22$ & $43.91$ & $18.21$ & $139.19$ \\
 & Zen~4 7960X & $8.48$ & $44.87$ & $41.41$ & $\mathbf{21.41}$ & $\mathbf{15.73}$ & $\mathbf{94.45}$ \\
 & $2\times$Xeon~6530 & $10.55$ & $59.49$ & $55.99$ & $59.27$ & $30.09$ & $166.64$ \\
 & Xeon~6 & $\mathbf{6.63}$ & $38.40$ & $35.05$ & $37.12$ & $23.81$ & $148.42$ \\
P4 & RTX~5090 & $19.86$ & $\mathbf{23.53}$ & $\mathbf{24.55}$ & $74.66$ & $133.10$ & $133.09$ \\
\bottomrule
\end{tabular}%
}

\end{table*}

One output per slot can coexist with a longer wait for each payload. Slot $k$ starts at $r_k$, but the pipeline verifies the preceding payload at $v_{k-1}$. Measuring from the current release or the payload's own release gives
\begin{equation}\label{eq:cadence_payload}
\begin{aligned}
D_k^{\mathrm{out}}&=v_{k-1}-r_k,\\
L_{k-1}^{\mathrm{payload}}&=v_{k-1}-r_{k-1}=D_k^{\mathrm{out}}+T_{\mathrm{slot}}.
\end{aligned}
\end{equation}
The first interval tests output cadence against $T_{\mathrm{slot}}=500~\mu$s. Since the payload entered at $r_{k-1}$, its own latency includes one additional slot. A receiver can verify an output just inside the cadence limit even when that payload has spent nearly two slots in the pipeline.

We compare schedules at a fixed offered load over a window $W$ of duration $|W|>0$. Of the $N_{\mathrm{PHY}}>0$ radio jobs due in that window, $M_{\mathrm{PHY}}$ finish late or never return. Each inference request contributes at most one valid decision to $V_{\mathrm{AI}}$. We seek the highest valid delivery rate $r_{\mathrm{AI}}$ subject to a miss limit $\epsilon$ and a mean power limit $P_{\max}$.
\begin{equation}\label{eq:joint_targets}
\begin{aligned}
m_{\mathrm{PHY}}(W)&=\frac{M_{\mathrm{PHY}}}{N_{\mathrm{PHY}}}\leq\epsilon,\\
r_{\mathrm{AI}}(W)&=\frac{V_{\mathrm{AI}}}{|W|},\\
\bar P(W)&=\frac{1}{|W|}\int_W P(t)\,dt\leq P_{\max}.
\end{aligned}
\end{equation}

Here $P(t)$ is instantaneous power. A decision counts only if the consumer reads the intended buffer sequence tag at time $t_j$. Because the observation can predate the request, we check both the deadline $d_j$ and the input's time to live (TTL). The latter starts at the observation time $s_j$.
\begin{equation}\label{eq:freshness_gate}
 t_j\le d_j,\qquad t_j-s_j\le\mathrm{TTL}_j,
\end{equation}
A rejected request and an expired decision both contribute zero to $V_{\mathrm{AI}}$. Because acting on an expired decision can change the radio state, we also track stale use and unsafe buffer reuse. Our targets are
\begin{equation}\label{eq:safety_counters}
N_{\mathrm{expired,applied}}=0,\quad N_{\mathrm{ownership\ hazard}}=0.
\end{equation}
The first counter records expired decisions the consumer accepts, or would accept in replay. The second counts unsafe buffer reuse. Two policies can deliver similar numbers of valid decisions while differing on either counter. Model accuracy and decoding correctness are tested separately.

For radio traffic, only a verified, on-time payload contributes useful bits. Among transport blocks $\mathcal I(W)$ due in $W$, block $i$ contributes $b_i$ bits once if it passes CRC and arrives at $t_i$ by $d_i$. A missing block contributes zero even if its decoder ran.

Let $Q(W)$ count those bits and $E(W)=|W|\bar P(W)>0$ be the energy at the stated boundary. Dividing rate and power by the same nominal bandwidth $F>0$ in MHz gives
\begin{equation}
\begin{aligned}
 Q(W)&=\sum_{i\in\mathcal I(W)} b_i\,\mathbf{1}[\mathrm{CRC}_i=\mathrm{pass},\ t_i\le d_i],\\
 \eta_{\mathrm{radio}}(W)&=\frac{Q(W)}{E(W)}
 =\frac{Q(W)/(|W|F)}{\bar P(W)/F}.
\end{aligned}
\label{eq:eta_radio}
\end{equation}
In~(\ref{eq:eta_radio}), the indicator counts only successful deliveries. A lower power intensity in W/MHz implies more verified bits per joule only at equal on-time rate per megahertz and a common power boundary. Package, card and supply readings alone cannot establish this ranking.

\subsection{Testbeds and Measurement Boundaries}
\newcommand{\measurementboundaries}{%
\begin{table}[t]
\centering
\footnotesize
\setlength{\tabcolsep}{3pt}
\renewcommand{\arraystretch}{1.13}
\begin{tabular}{@{}>{\raggedright\arraybackslash}p{.26\linewidth}>{\raggedright\arraybackslash}p{.70\linewidth}@{}}
\toprule
\multicolumn{2}{@{}l}{\textbf{Measurement Boundaries}}\\
\midrule
Sparse T5 & Input ready to receiver return, excluding the gap before the next request.\\
Paced output & Verify the previous payload from the current release. Its own latency adds one slot.\\
GPU batch & All $B$ requests ready to batch completion, excluding assembly.\\
Shared core & Count late PHY completions, AI guard crossings and expired applications separately.\\
K3 supply & Measured (K3-M) includes memory and peripherals. Low (K3-L) and high (K3-H) assume 8.5 and 17~W.\\
Pkg or card & T5 package includes transmission and simulation. The card excludes the 50-W host budget. Both exclude chassis and cooling.\\
\bottomrule
\end{tabular}
\end{table}%
}
Table~\ref{tab:test_matrix} distinguishes the individual operations from the receiver tests. Sparse 100-MHz requests (T5) isolate host time after offload. The 40-MHz K3 replay (T6) tests output cadence at a measured DC input. Only the separate 20-MHz replay (T7) runs radio and inference together. The two K3 tests use different synthetic inputs.

The K3 receiver builds on EURECOM's \texttt{riscv-\allowbreak k3-\allowbreak port} branch of OAI~\cite{knopp2026chengdu}. We used a second K3 running the Duranta branch to check the core ranking independently. Supplementary Table~S1 gives the measurement boundaries for each platform, including the Qualcomm IQ-9075 reference~\cite{knopp2026onesummit}.

A GPU kernel can finish while its caller awaits the transfer. A receiver may likewise verify a payload while retaining workspace for the next slot. We therefore time calls at the caller and track resource release separately to capture delays hidden behind standard AAL completion callbacks.

\begin{figure*}[t]
\centering
\includegraphics[width=\textwidth]{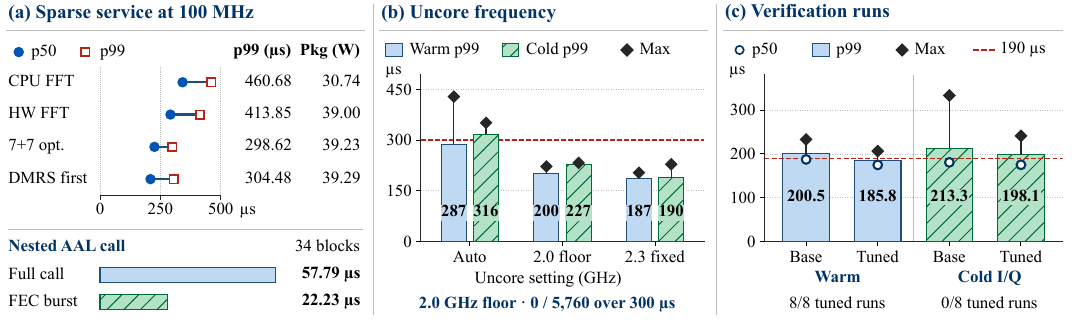}
\caption{Sparse 100-MHz requests. (a) Hardware (HW) FFT runs on VRB2. The optimized (opt.) path uses two seven-symbol batches. The first symbol carries the demodulation reference signal (DMRS) in this test. FEC time is part of the AAL call. (b) The frequency floor applies to the cache interconnect. (c) The independent warm and cold tests exclude the historical outlier. Pkg is package power.}
\label{fig:host}
\end{figure*}

\begin{table*}[t]
\caption{Measured Sparse T5 Requests on Four 3.5-GHz Cores With VRB2 LDPC. Stage Percentiles Are Independent}
\label{tab:vrb2_steelman}
\centering
\footnotesize
\setlength{\tabcolsep}{8pt}
\begin{minipage}{\linewidth}\footnotesize The columns $p50$, $p95$ and $p99$ give latency percentiles. FFT splits 7+7, 6+8 and 8+6 count symbols in one slot. In 1+6 the host processes the demodulation reference signal (DMRS) symbol before the other six in the first batch. The 17+17 split counts LDPC code blocks. LLR denotes log-likelihood ratio.\end{minipage}\par\smallskip
\renewcommand{\arraystretch}{1.08}
\resizebox{\textwidth}{!}{%
\begin{tabular}{lrrrrrr}
\toprule
Path & $p50$ ($\mu$s) & $p95$ ($\mu$s) & $p99$ ($\mu$s) & Max ($\mu$s) & $\le500~\mu$s & Package (W)\\
\midrule
CPU FP16 FFT (4 cores, by symbol) & 341.74 & 446.77 & 460.68 & 469.63 & 720/720 & \textbf{30.74} \\
VRB2 FFT + radix-4 recombination & \textbf{291.51} & \textbf{331.71} & \textbf{413.85} & 580.15 & 717/720 & 39.00 \\
\midrule
Overlapped path & $p50$ ($\mu$s) & $p95$ ($\mu$s) & $p99$ ($\mu$s) & Max ($\mu$s) & $>300~\mu$s & Package (W)\\
\midrule
Baseline 7+7 path & 244.67 & 289.69 & 344.93 & 484.82 & 49/1{,}440 & \textendash{} \\
\textbf{Optimized 7+7 (confirmed)} & \textbf{225.27} & \textbf{240.20} & \textbf{298.62} & \textbf{387.87} & \textbf{14/1{,}440} & \textbf{39.23} \\
Optimized 6+8 & 221.43 & 260.33 & 345.39 & 440.42 & 22/1{,}440 & \textendash{} \\
Optimized 8+6 & 230.10 & 272.83 & 359.29 & 447.64 & 37/1{,}440 & \textendash{} \\
DMRS-first (1+6) + early CB delivery & \textbf{209.00} & 243.73 & 304.48 & 865.62 & 17/1{,}440 & 39.29 \\
DMRS-first + 17+17 split LDPC & 226.59 & 257.59 & 333.25 & 435.94 & 21/1{,}440 & \textendash{} \\
\midrule
Nested AAL interval & $p50$ ($\mu$s) & $p95$ ($\mu$s) & $p99$ ($\mu$s) & \multicolumn{3}{l}{Owner}\\
\midrule
Entry to lock & 0.09 & 0.35 & 0.64 & \multicolumn{3}{l}{Host}\\
Buffer preparation & 2.91 & 3.85 & 8.44 & \multicolumn{3}{l}{Host}\\
Dynamic LLR scaling and submit preparation & 22.06 & 28.01 & 29.58 & \multicolumn{3}{l}{Host}\\
Submit to last completion & 22.23 & 29.98 & 34.65 & \multicolumn{3}{l}{Host/VRB2}\\
Result delivery and release & 9.12 & 12.87 & 14.13 & \multicolumn{3}{l}{Host}\\
\textbf{Full AAL call (nested total)} & \textbf{57.79} & \textbf{67.78} & \textbf{78.56} & \multicolumn{3}{l}{\textbf{Mixed}}\\
\bottomrule
\end{tabular}%
}\par\smallskip
\begin{minipage}{\linewidth}\footnotesize
FFT placement gives medians of four run percentiles (720 requests per row). Overlap pools eight runs (1{,}440 per row). DMRS-first uses separate windows. The nested call covers 34 blocks. Package power includes transmission and channel simulation.
\end{minipage}
\end{table*}

\section{Look-Aside Offload Overhead and Power Crossover}\label{sec:act1}

An O-DU scheduler cannot rank AAL engines from bare kernel times alone. Packing four $Z=32$ blocks on K3-A100 cost under $60~\mu$s per block, yet the caller waited about $239~\mu$s for the batch (Table~S10). Pooling work across cells adds batch assembly and transfer delay.

\subsection{Batch Size and the Cost of Returning Data}

Fig.~\ref{fig:cross_phy} compares individual operations. Table~\ref{tab:cross_phy} times a complete request, covering all 14 symbols in a slot for the FFT or one BG1 code block for decoding.

For a 1K FFT request, all four x86 processors finished before the RTX~5090 returned a result, while both K3 core types took longer. At 4K the ordering reversed even against the fastest x86 core, Xeon~6. Among the hosts, Xeon~6 outpaced the higher-clocked Core~i5 on every symbol kernel.

On K3-A100, planar Bailey factorization~\cite{bailey1990ffts} in banked TCM cut single-symbol FFT time by factors of $4.3$ to $6.7$ relative to portable \texttt{FFTW3f} (Section~S-A). For the 16-KiB CRC-24A request, every local processor finished ahead of the GPU. The two K3 medians were about $2.5~\mu$s, compared with $15~\mu$s for the GPU round trip.

In the single-block test at eight sweeps, the X100 led at $Z=32$ and the A100 at $Z=384$ (Table~\ref{tab:cross_phy}). Batch size also mattered. Zen~4 returned a single $Z=384$ block sooner than the GPU. Once eleven blocks were ready, the GPU needed less than half as much time per block as four Zen~4 cores, including transfers.

Even at a fixed batch size, the consumer's location matters. With 1{,}024 blocks ready, the GPU kernel took $0.81~\mu$s per block. Including the transfers for a host caller raised this to $1.31~\mu$s per block (Section~S-A). Both figures assume the batch is already assembled.

On the IQ-9075, EURECOM demonstrated a single-layer uplink in Tokyo~\cite[slides~12, 19, 22]{knopp2026onesummit}. The Chengdu timings for two-layer symbol processing on Adreno~\cite[slide~13]{knopp2026chengdu} and decoding on Hexagon~\cite[slide~20]{knopp2026chengdu} used different workloads. The two times cannot be added (Section~S-A). Consequently, 6G AAL timing descriptors shall specify caller transfer boundaries.

\begin{table*}[t]
\caption{T6 at 40~MHz. Connected K3 Reception, Four-Core x86 Reference and GPU Batches Ready at Dispatch}
\label{tab:power_multiplatform}
\centering
\footnotesize
\begin{minipage}{\linewidth}\footnotesize $C$, $Z$ and $I$ denote block count, lifting size and sweeps. 16QAM denotes 16-point quadrature amplitude modulation. Single-input single-output (SISO) and multiple-input multiple-output (MIMO) timings are in $\mu$s. The suffixes C and S in host labels count cores and sockets. $B$ counts ready requests.\end{minipage}\par\smallskip
\setlength{\tabcolsep}{5pt}
\renewcommand{\arraystretch}{1.13}
\resizebox{\textwidth}{!}{%
\begin{tabular}{lrrrrrr}
\toprule
\multicolumn{7}{l}{\textbf{Connected K3, 106 PRBs, 16QAM, $C=4$, $Z=384$, $I=5$, three runs of 12{,}500 steps per mode}}\\
Mode & $p50$ ($\mu$s) & $p99$ ($\mu$s) & DC (W) & W/MHz & $>500~\mu$s & Origin\\
\midrule
Serial & $615.1$--$616.2$ & $636.0$--$637.8$ & $14.17$--$14.28$ & $0.354$--$0.357$ & $37{,}500/37{,}500$ & Same payload (excl.\ check) \\
Unpaced & $431.8$--$436.5$ & $452.0$--$456.8$ & $15.25$--$15.27$ & $0.381$--$0.382$ & $1/37{,}500$ & Step start (excl.\ check) \\
\textbf{Paced ($500~\mu$s)} & $434.7$--$437.4$ & $\mathbf{446.5\text{--}455.8}$ & $\mathbf{14.84\text{--}14.92}$ & $\mathbf{0.371\text{--}0.373}$ & $\mathbf{0/37{,}500}$ & Current release (incl.\ check) \\
\midrule
\multicolumn{7}{l}{\textbf{Four-core x86, 106 PRBs, $Z=224$, SISO $14\times2$K and $C=4$, MIMO $56\times2$K and $C=8$}}\\
Platform & SISO $p50$ & SISO $p99$ & MIMO $p50$ & MIMO $p99$ & Cells/node & Nodes for 64 cells\\
\midrule
Core~i5-14400F (4C AVX2) & $118.2$ & $149.8$ & $452.1$ & $502.6$ & $3$ & $22$ \\
Zen~4 7960X (4C AVX-512) & $\mathbf{97.2}$ & $\mathbf{127.1}$ & $\mathbf{207.5}$ & $281.5$ & $6$ & $11$ \\
$2\times$Xeon~6530 (4C FP16, 64C 2S) & $165.1$ & $174.6$ & $332.5$ & $340.0$ & $16$ & $4$ \\
\textbf{Xeon~6 SoC (4C FP16, 20C 1S)} & $125.5$ & $137.6$ & $254.0$ & $\mathbf{277.2}$ & $5$ & $13$ \\
\midrule
\multicolumn{7}{l}{\textbf{RTX~5090, NVIDIA CUDA parallel computing platform with private Multi-Process Service, 106 PRBs, 16QAM, $C=4$, $Z=384$, $I=5$}}\\
Batch $B$ & $p50$ ($\mu$s) & $p99$ ($\mu$s) & Card (W) & Host pkg (W) & Card W/cell & Card+pkg (W/cell)\\
\midrule
$1$ / $8$ & $159.0 / 179.1$ & $169.4 / 182.4$ & $76.55 / 102.06$ & $+50.0$ & $76.55 / 12.76$ & $126.55 / 19.01$ \\
$\mathbf{16}$ / $\mathbf{32}$ & $193.7 / 234.4$ & $200.8 / 239.8$ & $124.93 / 163.91$ & $+50.0$ & $7.81 / 5.12$ & $\mathbf{10.93 / 6.68}$ \\
$39$ / $42$ & $248.2 / 258.1$ & $259.0 / 265.1$ & $178.65 / 181.77$ & $+50.0$ & $4.58 / 4.33$ & $5.86 / 5.52$ \\
$48$ / $\mathbf{64}$ & $351.9 / 395.8$ & $360.5 / 404.3$ & $166.95 / 175.59$ & $+50.0$ & $3.48 / 2.74$ & $4.52 / \mathbf{3.52}$ \\
64 (energy counter) & \textendash{} & \textendash{} & $202.78$ & $+50.0$ & $3.17$ & $\mathbf{3.95}$ \\
\bottomrule
\end{tabular}%
}\par\smallskip
\begin{minipage}{\linewidth}\footnotesize
Only paced K3 timing includes verification from the current release. The four-core x86 MIMO tests use $Z=224$ and K3 uses $Z=384$, precluding a direct ranking. Node counts are projections. GPU timing excludes batch assembly. The 50-W host power budget matches RAPL scope. Power excludes chassis, power supply and cooling.
\end{minipage}
\end{table*}

\subsection{Host Processing After Look-Aside Offload at 100~MHz}\label{sec:vrb2_mem}

On Xeon~6 we timed each sparse 100-MHz request from I/Q sample availability to receiver return (Fig.~\ref{fig:host})~\cite{oranAalFec,dpdkVrb2}. VRB2 handled decoding in every schedule. Within the same request, we timed the host's work before submission and after the device signaled completion.

\begin{figure}[t]
\centering
\includegraphics[width=\columnwidth]{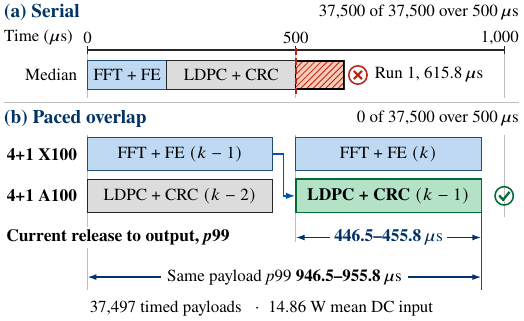}
\caption{K3 at 40~MHz. The 4+1 labels count cores. Four X100s run FFTs and one demaps in the front end (FE). Four A100s decode and one coordinates. Both clocks stop at verification of the preceding payload. Widths are schematic.}
\label{fig:dual_slot}
\end{figure}

\measurementboundaries

We use the median ($p50$) for a typical request and the 95th and 99th percentiles ($p95$, $p99$) for slow returns. The package power readings include transmission and channel simulation.

Preparing the input took almost as long as waiting for the decoder. The host spent a median $22.06~\mu$s scaling and packing log-likelihood ratios (LLRs). The median interval from submission to the last hardware completion was $22.23~\mu$s (Table~\ref{tab:vrb2_steelman}). The host still had to dequeue the results and write them back before the AAL call returned. The stage medians need not sum to the median call time.

The earlier AVX2 receiver exceeded the slot budget even with FEC offload and the FFT excluded from the timer. On four cores we combined an FP16 front end with direct writeback to the hybrid automatic repeat request buffer. The 7+7 split lets the host submit the second batch of seven symbols before recombining the first (Section~S-B).

\begin{figure*}[t]
\centering
\includegraphics[width=\textwidth]{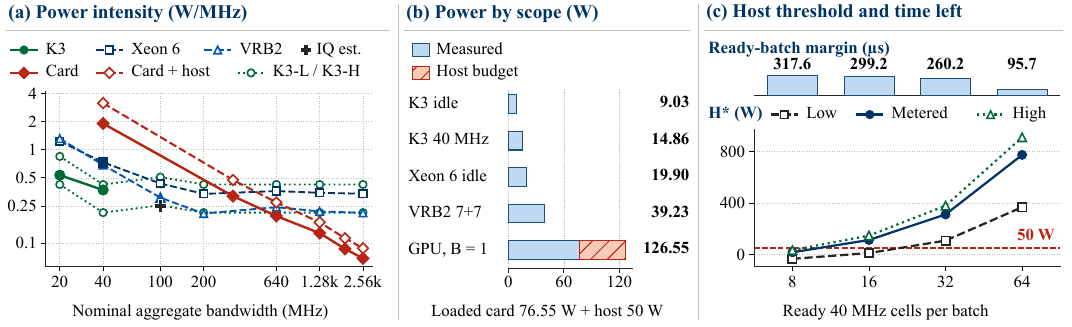}
\caption{Power and time at different scales. (a) Filled symbols show measurements. Open symbols show assumptions, interpolation or replication. Grey marks the external IQ-9075 estimate. (b) VRB2 uses two seven-symbol FFT batches. At $B=1$ the loaded card is measured and host power assumed. (c) $H^*$ is the host power at which the GPU and K3 draw equal power per cell. Time left excludes batch assembly. Power excludes chassis, power supply and cooling.}
\label{fig:power}
\end{figure*}

Moving the FFT to hardware cut $p95$ by about $115~\mu$s and increased package power by about $8.3$~W. Even so, three of 720 requests exceeded $500~\mu$s. For the separate 7+7 comparison, host tuning also reduced $p95$ (Table~\ref{tab:vrb2_steelman}).

Processing the demodulation reference signal (DMRS) first and delivering completed blocks early gave the lowest median. One warm request nevertheless took about $866~\mu$s. The optimized 7+7 split had a higher median but returned more requests within $300~\mu$s.

Changing the schedule moved the submission earlier. The time spent preparing the input also depended on the speed of the cache interconnect.

We held core speed fixed on the 7+7 prefetch path~\cite{intelPfBbConfig,dpdkVrb2}. Under automatic scaling the cache interconnect slowed during processing and host cycles per instruction nearly doubled. Setting a 2.0-GHz floor cost an additional $2.5$--$2.6$~W. All 5,760 baseline requests across two runs then finished within $300~\mu$s.

Locking the interconnect at 2.3~GHz in the second run shortened the tail further at a cost of another $4.7$~W (Tables~S2 and~S10).

Input placement mattered even at a fixed clock rate. We evicted cold I/Q samples before timing and left warm samples in cache. Cold input generated $17.8$ times the median host read traffic of warm input. In independent verification runs, tuning the front end and removing redundant writes reduced $p99$ at similar package power (Section~S-B).

The tuned receiver met our prespecified $190~\mu$s target for $p99$ in all eight warm rounds and no cold rounds. Every timed request in those verification runs finished within $300~\mu$s. Section~S-B reports an earlier outlier and distinguishes measured timings from memory projections.

In those verification runs, the median gap between requests exceeded 6~ms for warm and cold inputs. Continuous slot reception leaves no such gap. Look-aside \texttt{AAL\_PUSCH\_FEC} timing contracts shall therefore bind to interconnect clock floors and input cache residency.

\subsection{Output Cadence and Payload Latency at 40~MHz}
We paced the 40-MHz K3 receiver at one new payload per slot. While the front end processes payload $k$, the receiver verifies payload $k-1$. Each FFT output feeds subcarrier extraction and soft demapping before decoding. The two clocks in Fig.~\ref{fig:dual_slot} start one slot apart and stop at the same verification event.\par
We rotated three schedules on the same board and replayed the same three synthetic I/Q test vectors. After warmup we recorded three runs of 12,500 steps per mode.

Every serial step in Table~\ref{tab:power_multiplatform} exceeded $500~\mu$s even before verification. With overlap, the two stages work on successive payloads (Fig.~\ref{fig:dual_slot}).

All 37,500 scheduled outputs across the three paced runs met the deadline and passed CRC-24A and bytewise comparison. From the current release to verification, $p99$ ranged from $446.5$ to $455.8~\mu$s. Because each payload entered one slot earlier, its own $p99$ ranged from $946.5$ to $955.8~\mu$s. We excluded the first output of each run from the payload latency calculation since its input arrived during warmup.

Overlap alone was insufficient. With the decoder in external dynamic random-access memory (DRAM), all 2,000 paced steps missed their deadlines. In a separate unpaced test with overlap and TCM, twelve scalar FFT steps exceeded $500~\mu$s. None did with vectorized \texttt{FFTW3f} (Section~S-B).

\begin{figure*}[t]
\centering
\includegraphics[width=\textwidth]{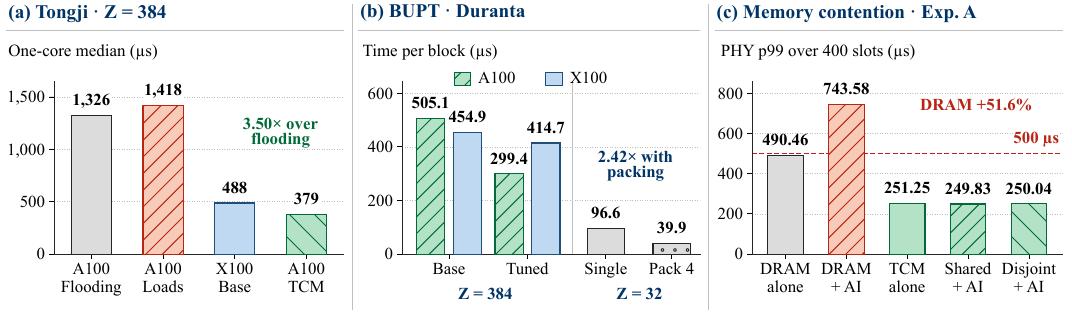}
\caption{K3 decoder measurements. (a) Changes to loads, decoding order and layout on the A100 with a fixed X100 reference. (b) OpenXGLab at Beijing University of Posts and Telecommunications (BUPT) tested core ranking and packing of short code blocks separately in the Duranta branch. (c) PHY $p99$ over 400 slots in Experiment~A with inference using the same or separate TCM banks.}
\label{fig:locality}
\end{figure*}

The paced receiver drew a mean of $14.86$~W at the board's DC input, including idle draw and onboard peripherals. The FNIRSI FNB58 reported every 40~ms, too slowly to resolve individual slots. The meter lacked independent calibration, and some current may have bypassed it over the Universal Serial Bus (USB) network link. Section~S-A describes the integration window.

By the time the decoder verifies a payload, the front end already uses its cores and buffers for the next slot. Under shared-silicon AAL scheduling, an inference task waits for core release even when verification finishes early.

\subsection{Power per Cell Under GPU Pooling}
One K3 board served one cell in the paced replay. Pooling cells on a GPU spreads the host cost, but the first request waits for the last. Only then does the timer in Table~\ref{tab:power_multiplatform} start. From that point, the RTX~5090 took $182.4~\mu$s at $p99$ for $B=8$ cells and $404.3~\mu$s for $B=64$ (Fig.~\ref{fig:power}). For a batch service time $T_B$, the margin $T_{\mathrm{slot}}-p99(T_B)$ shall also cover arrival skew and batch assembly. Using the batch timer alone to admit a request gives no percentile guarantee for the full delay.

Let $P_E$ be the input power of one K3 board serving a cell. Since $B$ such boards draw $B P_E$ in total, a GPU serving the same $B$ cells has to share that budget with its host. Subtracting the card power $P_{\mathrm{card}}(B)$ gives the break-even host power budget,
\begin{equation}
H^*(B; P_E) = B P_E - P_{\mathrm{card}}(B).
\label{eq:host_crossover}
\end{equation}
Using the measured K3 input and polling the GPU card gives an allowable host power of about $17$~W for eight ready cells and $113$~W for sixteen. With a $50$-W host budget, sixteen was the smallest batch tested for which the GPU estimate fell below the measured K3 power per cell. The same held for the high K3 estimate. Under the low K3 assumption, the first such batch contained 32 cells (Fig.~\ref{fig:power}(c)).

At $B=64$, the same host budget gives $3.52$~W per cell using the polled card power and $3.95$~W using the energy counter.

Only the K3 supply measurement includes onboard memory and peripherals. The board drew about $9$~W even at idle, above the low K3 assumption. The server readings exclude chassis overhead, conversion losses, cooling, host memory and fronthaul optics. Accounting for these costs could move the crossover in~(\ref{eq:host_crossover}) to larger batches. Table~S3 gives the idle power assumed for each Xeon socket.

Table~S3 compares the GPU with replicated Xeon receivers that offload both FFT and FEC to VRB2. With polling and the same $50$-W host budget, the first sampled point favoring the GPU was 1{,}280~MHz of aggregate bandwidth. The estimates were $0.167$~W/MHz for the GPU system and $0.223$~W/MHz for the Xeon pool. For this VRB2 path only the 100-MHz point uses measured package power, which includes transmission and channel simulation.

Server density also affects the power attributed to each distributed unit. The Chengdu estimates for 100~MHz divide thermal design power among four Intel or eight AMD units~\cite[slide~7]{knopp2026chengdu}. This gives about $51$ and $25$~W per unit, respectively. The deployments in~\cite{beurdouche2026dense} used three and seven units. As (\ref{eq:eta_radio}) shows, a bit/J comparison still requires a common power boundary and equal on-time rates per megahertz.

At a single-cell or small site below this crossover, fixed host and card power cannot be amortized across cells. A 6G O-RAN AAL shall therefore govern intra-chip sharing of programmable baseband cores with edge inference.

\section{Asymmetric Vector PHY Co-Design and Freshness Admission}\label{sec:act2}

The 40-MHz receiver kept decoder data near active cores, yet concurrent inference contends for memory. Extending O-RAN AAL to shared silicon requires exposing bank locality and bounding inference admission.

\subsection{Decoder Layout and Core Selection}\label{sec:k3_tcm}
The 40-MHz receiver uses A100 cores to decode blocks with $Z=384$. At that same lifting size, the original OAI port ran faster on the X100 (Fig.~\ref{fig:locality}). In this comparison the X100 ran at $2.2$~GHz and the wider A100 at $1.8$~GHz.

A full vector load on the A100 spans 128 bytes. The decoder repeatedly reads shifted rows of $Z$ messages, so these loads can be unaligned, as in the original OAI decoder~\cite{knopp2026chengdu}. To keep each load contiguous across the row boundary, we place a second copy immediately after the first. We combine this aligned $2Z$ layout in nearby TCM with a layered schedule~\cite{hocevar2004layered,chen2002nms}. Each layer uses the preceding update immediately, whereas flooding waits for a full sweep.

We ran all three versions of the decoder on one K3-A100 core using the same 240 blocks with $Z=384$. We fixed the bit energy to noise density ratio $E_b/N_0$ at 6~dB. All three decoded every block correctly (Table~S4).

The original A100 decoder took a median $1{,}326~\mu$s against about $488~\mu$s for the fixed X100 flooding reference. Changing only the loads raised the A100 median to $1{,}418~\mu$s. With mirrored rows in nearby TCM and layered decoding, the A100 median fell to $379~\mu$s, below the X100 reference.

To compare schedules on the A100 at equal sweep counts, we included the initial check-node sweep omitted by the flooding counter. Both schedules took four sweeps on 217 of 240 blocks. On these blocks, layered decoding in TCM gave a $3.50\times$ speedup over the original A100 decoder. The remaining blocks needed five flooding sweeps and four layered sweeps.

The Duranta branch of OAI reproduced the reversal on a second K3 (Fig.~\ref{fig:locality}(b)). The A100 initially trailed the X100. After optimization it took $299.4~\mu$s against $414.7~\mu$s for the X100, a $1.39\times$ speedup. The two implementations used different baselines and sweep protocols, so the agreement concerns the ordering within each test.

Each pair of adjacent K3-A100 cores shares two nearby TCM banks. Eight A100 cores together sustained about $122$~GB/s in reads from TCM, compared with $30$~GB/s from LPDDR5. Access depended on the requesting core. Vector reads from K3-X100 failed verification on every core--bank pair tested (Table~S11).

\begin{figure*}[t]
\centering
\includegraphics[width=\textwidth]{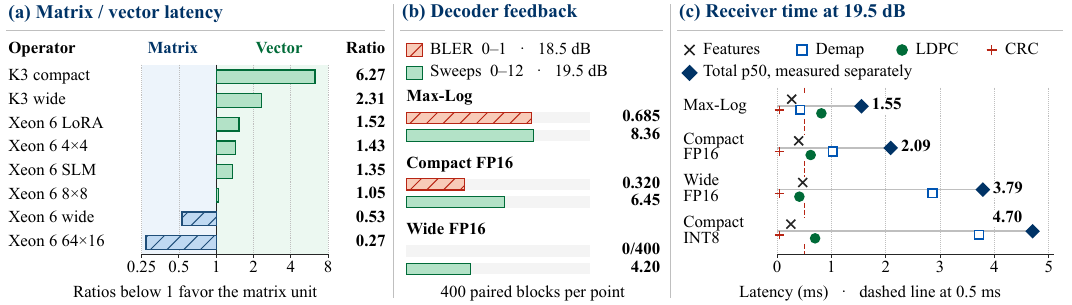}
\caption{From operator cost to receiver time. (a) Matrix time divided by vector time includes the stated packing costs. Values below one favor the matrix path. LoRA is low-rank adaptation and SLM is a small language model. (b) Coded block error rate (BLER) uses $18.5$~dB and decoder sweeps use $19.5$~dB. (c) Diamonds give independently timed receiver medians at $19.5$~dB.}
\label{fig:operators}
\end{figure*}

\begin{table*}[t]
\caption{T4 on One K3-A100 Core. Simulated I/Q With 400 Paired Single-CB Transport Blocks per Signal-to-Noise Ratio (SNR)}
\label{tab:closed_loop}
\centering
\footnotesize
\begin{minipage}{\linewidth}\footnotesize Bit error rate (BER) precedes decoding. BLER counts failed blocks after at most $I_{\max}$ sweeps. Features and Demap give feature extraction and demapping times.\end{minipage}\par\smallskip
\setlength{\tabcolsep}{4pt}
\renewcommand{\arraystretch}{1.13}
\resizebox{\textwidth}{!}{%
\begin{tabular}{llrrrrrrr}
\toprule
SNR and limit & Demapper & BER & BLER & Mean sweeps & Features ($\mu$s) & Demap ($\mu$s) & FEC ($\mu$s) & Total $p50$ ($\mu$s) \\
\midrule
\multirow{4}{*}{$18.5$~dB, $I_{\max}=8$} & Max-Log & 0.1287 & 0.6850 & 8.00 & 269.6 & 425.0 & 795.4 & 1{,}533.0 \\
 & Compact FP16 RVV & 0.1493 & 0.3200 & 7.93 & 398.3 & 1{,}027.0 & 789.0 & 2{,}261.3 \\
 & Compact Online INT8 & 0.1510 & 0.4700 & 7.99 & 252.8 & 3{,}718.4 & 786.7 & 4{,}800.0 \\
 & Wide FP16 RVV & 0.1125 & \textbf{0/400} & \textbf{5.16} & 470.8 & 2{,}861.9 & \textbf{505.1} & 3{,}882.9 \\
\midrule
\multirow{4}{*}{$19.5$~dB, $I_{\max}=12$} & Max-Log & 0.1186 & 0/400 & 8.36 & 269.6 & 424.9 & 815.6 & 1{,}553.5 \\
 & Compact FP16 RVV & 0.1390 & 0/400 & 6.45 & 398.3 & 1{,}027.0 & \textbf{618.3} & 2{,}092.0 \\
 & Compact Online INT8 & 0.1409 & 0/400 & 6.78 & 252.8 & 3{,}716.8 & 699.6 & 4{,}702.7 \\
 & Wide FP16 RVV & 0.0998 & 0/400 & \textbf{4.20} & 470.8 & 2{,}861.8 & \textbf{410.6} & 3{,}787.2 \\
\bottomrule
\end{tabular}%
}\par\smallskip
\begin{minipage}{\linewidth}\footnotesize
For zero errors in 400 independent trials, the one-sided 95\% binomial upper bound is $7.46\times10^{-3}$. CRC takes $42.0$--$42.1~\mu$s at $p50$. All totals exceed one slot.
\end{minipage}
\end{table*}

DMA transfers into TCM were slower than transfers out of it. Table~S11 reports both DMA rates and a separate test of register pressure on K3-A100.

On the second K3, an aligned 384-byte copy on K3-A100 took $23.9$~ns in a nearby TCM bank and at least $1{,}252$~ns in a remote bank. To place that decoder on another core, an O-DU scheduler needs AAL discovery to expose which local bank holds its buffer.

In a separate test on the second K3, packing four short blocks into one vector reduced the time per block. For larger blocks, both decoder implementations scaled nearly eightfold on eight A100 cores. Table~S4 separates these tests from the paired core comparison.

In Experiment~A, three inference threads using 8-bit integers (INT8) shared DRAM with a layered min-sum decoder. Over 400 slots the PHY $p99$ rose from about $490$ to $744~\mu$s, crossing the slot deadline. With the radio working set in TCM, $p99$ stayed near $250~\mu$s in isolation and under contention. Using separate TCM banks gave no clear advantage over sharing banks in this test (Fig.~\ref{fig:locality}(c)). Keeping PHY state off external DRAM is thus the primary AAL placement rule.

\subsection{From Operator Timing to Receiver Latency}

A core may have direct access to the data and still have to repack them for a matrix unit. In a product of $M\times K$ and $K\times N$ matrices, $M$ and $N$ set the output shape and $K$ is the inner dimension. Fig.~\ref{fig:operators}(a) includes the cost of packing these inputs where required.

In single-stream small language model (SLM) decoding, $M=1$ leaves only one useful row in a 16-row tile. Xeon~6 \texttt{AVX512-FP16} finished in $3.33~\mu$s against $4.50~\mu$s for AMX. Rotary embeddings, normalization and depthwise convolutions do not map directly to these matrix interfaces. For the dApp policy network, GPU synchronization more than doubled the time seen by the caller (Table~S5).

Packing can cost more than the arithmetic it enables. The K3 matrix unit IME-2 (\texttt{smt.\allowbreak vfwmadot}~\cite{spacemitIme2026}) trailed RVV at every tested $K$ once we included packing and conversion to 32-bit floating point (FP32). In the paired demappers, IME-2 took $2.31$--$6.27$ times as long as RVV. Both used FP32 accumulation over 1,024 resource elements (REs). Each RE spans one subcarrier in one symbol. Table~S11 distinguishes this comparison from the register-resident throughput test.

The crossover on Xeon~6 also depends on shape. In the mixed-shape tests, AMX led for a $16\times16$ output at $K=32$, while vectors led for $8\times8$ at $K=16$. Table~S11 gives the separate comparison with prepacked inputs at a fixed shape.

\begin{figure*}[t]
\centering
\includegraphics[width=\textwidth]{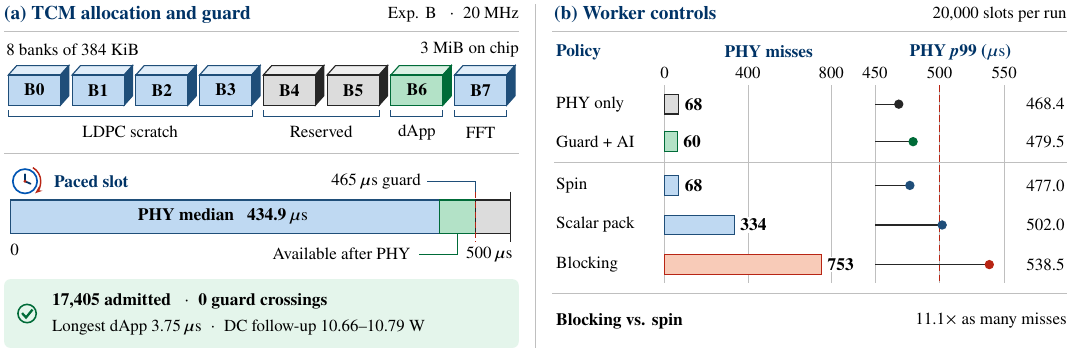}
\caption{Experiment B at 20~MHz. (a) Banks B0--B3 hold decoder scratch, B4--B5 reserve 768~KiB for weights and key/value data, B6 holds dApp data and B7 serves the PHY. Green marks time until the guard, the latest permitted finish. (b) The $753/68$ ratio compares blocking with spinning workers. The 60 misses in the guarded run and the separate DC measurements belong to different comparisons.}
\label{fig:guard}
\end{figure*}

Widening brain floating point (BF16) preserves FP32 partial sums. For MIMO projections, native FP16 ran roughly three to four times faster on both K3-A100 and Xeon~6. Table~S5 identifies the K3 projections extrapolated from measured tiles and distinguishes them from local reuse and amortized GPU streams.

A demapper that gives the decoder better soft bits can reduce the number of sweeps. Whether that frees the core any sooner depends on the time spent producing those bits. In T4 we therefore timed the receiver with each demapper in place.

Max-Log estimates bit likelihoods from the most likely candidates. In GPU simulations, we interpolated the signal-to-noise ratio (SNR) required for a block error rate (BLER) of 0.1. Wide FP16 needed $2.34$~dB less than Max-Log (Section~S-C).

We then replayed simulated I/Q on one K3-A100 core, using 400 paired single-CB transport blocks per point (Table~\ref{tab:closed_loop}). At $18.5$~dB, compact FP16 increased the uncoded bit error rate (BER) but cut coded BLER from $0.685$ to $0.320$. With wide FP16, none of the 400 blocks failed.

For matched serial calls, let $\Delta\bar T_{\mathrm{nonFEC}}$ denote the extra mean time outside decoding relative to Max-Log. For a net receiver speedup, the mean time saved in decoding has to exceed this extra cost,
\begin{equation}
\Delta\bar T_{\mathrm{nonFEC}} < \bar T_{\mathrm{FEC}}^{\mathrm{MaxLog}} - \bar T_{\mathrm{FEC}}^{\mathrm{neural}}.
\label{eq:demap_breakeven}
\end{equation}
At $19.5$~dB, wide FP16 nearly halved the mean number of decoder sweeps, from $8.36$ to $4.20$. Because (\ref{eq:demap_breakeven}) compares means, we timed the full receiver separately to obtain its median. That median rose from $1.55$ to $3.79$~ms (Fig.~\ref{fig:operators}(c)). The time spent producing the soft bits more than offset the saving in the decoder.

Inline \texttt{AAL\_UPLINK\_High-PHY} pipelines cannot insert a neural stage unless~(\ref{eq:demap_breakeven}) holds after repacking. An asynchronous dApp can instead borrow a released core under AAL admission control if it returns that core before the next slot.

\subsection{Returning a Core to the Receiver}\label{sec:k3_cotenancy}
Experiment~B tests bounded AAL core lending by setting a return deadline on a borrowed core. After PHY release, the scheduler admits an inference fragment if it expects the dApp call to finish before the guard. In paced 20-MHz replay a primary core coordinates two LDPC workers and checks a $465~\mu$s guard before launching inference. Two banks reserved for an SLM remained idle (Fig.~\ref{fig:guard}(a)).

In 20,000 slots the scheduler admitted 17,405 dApp fragments. Even the longest fragment took only $3.75~\mu$s. None crossed the guard, and no CRC errors occurred.

\begin{figure*}[t]
\centering
\includegraphics[width=\textwidth]{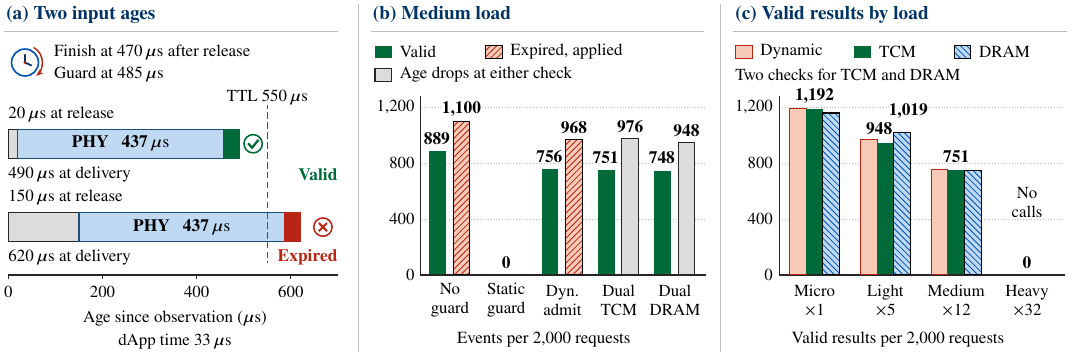}
\caption{Experiment C. (a) In this example both calls finish $470~\mu$s after release. The slot clock starts at release. Time to live (TTL) starts at observation. (b) Under Medium load, dynamic admission checks the execution budget. Both dual-check policies check age twice, using local TCM or external DRAM. (c) Load labels give dApp repetitions per request. All three policies in (c) reject every Heavy request.}
\label{fig:freshness}
\end{figure*}

\begin{table*}[t]
\caption{Experiment C. Policy Outcomes per 2,000 Requests at 20~MHz. Medium Uses 12 dApp Repetitions per Request}
\label{tab:k3_contract_runtime}
\centering
\footnotesize
\setlength{\tabcolsep}{4pt}
\renewcommand{\arraystretch}{1.13}
\resizebox{\textwidth}{!}{%
\begin{tabular}{llrrrrrrrr}
\toprule
Tier & Policy and placement & PHY $p99$ & PHY & Admitted & Valid & Expired & Stale & Flags / & dApp $p50$\\
 & & ($\mu$s) & misses & & on time & applied & dropped & crossings & ($\mu$s)\\
\midrule
None & PHY-only & $465.5$ & $0$ & $0$ & $0$ & $0$ & $0$ & $0/0$ & \textendash{} \\
\midrule
Medium & Unguarded & $469.9$ & $5$ & $2{,}000$ & $889$ & $1{,}100$ & $0$ & $50/256$ & $32.63$ \\
Medium & Static Guard & $474.3$ & $5$ & $0$ & $0$ & $0$ & $0$ & $0/0$ & \textendash{} \\
Medium & Dynamic Admission & $473.4$ & $2$ & $1{,}724$ & $756$ & $968$ & $0$ & $0/0$ & $32.63$ \\
Medium & Dual-Check (TCM) & $471.8$ & $5$ & $752$ & $751$ & $0$ & $976$ & $0/0$ & $32.71$ \\
Medium & Dual-Check (DRAM) & $467.0$ & $4$ & $751$ & $748$ & $0$ & $948$ & $0/0$ & $37.13$ \\
\midrule
Micro & Dual-Check (TCM) & $465.7$ & $2$ & $1{,}196$ & $1{,}192$ & $0$ & $795$ & $0/0$ & $2.83$ \\
Light & Dual-Check (TCM) & $474.9$ & $2$ & $949$ & $948$ & $0$ & $824$ & $0/0$ & $13.67$ \\
Light & Dual-Check (DRAM) & $467.5$ & $1$ & $1{,}023$ & $1{,}019$ & $0$ & $916$ & $0/0$ & $15.79$ \\
\midrule
Heavy & Unguarded & $58{,}070.1$ & $1{,}998$ & $2{,}000$ & $0$ & $2{,}000$ & $0$ & $2{,}000/2{,}000$ & $86.83$ \\
Heavy & Dual-Check (TCM) & $472.4$ & $5$ & $0$ & $0$ & $0$ & $0$ & $0/0$ & \textendash{} \\
Heavy & Dual-Check (DRAM) & $476.5$ & $4$ & $0$ & $0$ & $0$ & $0$ & $0/0$ & \textendash{} \\
\bottomrule
\end{tabular}%
}\par\smallskip
\begin{minipage}{\linewidth}\footnotesize
Admitted calls all finished. Valid means readable, on time and within the TTL. Stale drops combine age checks before and after execution. Flags count ownership errors for Dual-Check and slot overruns otherwise. Crossings count late dApp finishes and can overlap flags. Heavy includes backlog. The receiver-only row has no AI requests.
\end{minipage}
\end{table*}

The PHY can still miss its deadline in a slot where the scheduler declines to run inference. We observed 60 PHY misses with the guard and 68 with the receiver alone. Including housekeeping raised the guarded count to 63 (Table~S12).

The way workers waited had a larger effect on radio timing (Fig.~\ref{fig:guard}(b)). With vector packing, blocking instead of spinning saved the equivalent of $0.64$ cores but raised the miss count from 68 to 753.

In a separate power test, we alternated receiver-only and guarded execution for 60,000 slots per mode. The PHY missed 64 and 82 deadlines, respectively. The ordering reversed in the last round. Guarded inference completed 53,079 fragments without crossing the guard or introducing a decoding error. Table~S12 gives the power ranges for these runs.

Even when a dApp call finishes before the guard, its decision can expire before delivery. An AAL return lease alone therefore cannot guarantee valid control.

\subsection{Decision Freshness at Dispatch and Delivery}\label{sec:k3_expc}

Two decisions arrive $470~\mu$s after release. Because the observations were already $20$ and $150~\mu$s old at release, their ages at delivery are $490$ and $620~\mu$s. Both decisions meet the slot deadline, but only the first satisfies a $550~\mu$s lifetime. For an initial age $a$, the time to delivery $u_{\mathrm{del}}$ shall satisfy
\begin{equation}\label{eq:delivery_budget}
u_{\mathrm{del}}\le\min\{T_{\mathrm{slot}},\,\mathrm{TTL}-a\}.
\end{equation}
The earlier of the slot deadline and the input expiry limits useful service. A guard sets when the inference call shall finish, while the age test starts from the earlier observation.

In Experiment~C we held the 20-MHz single-antenna receiver and the dApp network fixed. Repeating the same call 1, 5, 12 or 32 times per request gave the Micro, Light, Medium and Heavy loads in Fig.~\ref{fig:freshness}. Within each tier, all policies saw the same sequence of input ages over 2,000 slots. Initial ages ranged from 0 to $180~\mu$s with a $550~\mu$s TTL. The consumer logged which decisions it would use without sending them to a live radio controller. Section~S-C gives the replay settings.

The Unguarded policy accepts every request. Static Guard budgets for the longest warmup call plus a margin and requires completion by $465~\mu$s. Dynamic Admission updates its estimate from recent calls and budgets for release before a $485~\mu$s guard. None of the three checks input age. Section~S-C gives the margins and update rules.

The Dual-Check runtime prototypes per-request 6G AAL freshness and ownership metadata. It rejects a request before dispatch if predicted delivery exceeds the lifetime and rechecks actual age at delivery. The producer marks the buffer ready with a sequence tag that the consumer acquires atomically. We tested this runtime in TCM and DRAM alongside the three baselines and PHY-only operation.

At Medium load the Unguarded policy would have used more expired decisions than valid ones (Table~\ref{tab:k3_contract_runtime}). Static Guard avoided stale use by rejecting every request.

Dynamic Admission finished all 1,724 admitted calls within the guard. Of these, 756 decisions were valid and the consumer would have used 968 expired ones. Dual-Check in TCM delivered 751 valid decisions with no stale uses, but the PHY missed five deadlines compared with two under Dynamic Admission.

Counting valid deliveries and PHY misses alone would favor Dynamic Admission on both measures. Requiring every decision used by the consumer to be fresh reverses that choice. Since the policies ran in separate windows, similar counts need not refer to the same requests. Supplementary Table~S6 gives all 21 configurations.

The original counter combined predicted expiry before dispatch with actual expiry at delivery. Only the first check can save the time spent computing an answer that the consumer will discard. Section~S-C bounds the two counts from the original logs.

To isolate the early check, we ran each policy for five rounds of 2,000 slots in TCM. Both policies checked age at delivery, with atomic ownership checks and estimate recovery disabled. Checking age before dispatch as well reduced the share of time spent on unusable results from about $56\%$ to less than $1\%$. Both policies admitted very few calls in the last round (Section~S-C).

\begin{figure*}[t]
\centering
\includegraphics[width=\textwidth]{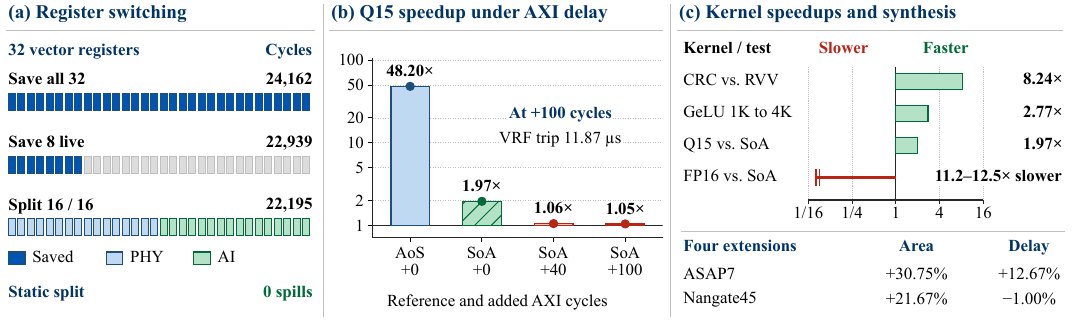}
\caption{Ara processor cycle simulations and logic synthesis. (a) Saving fewer live registers reduces transfers from the vector register file (VRF). (b) For signed 16-bit data with 15 fractional bits (Q15), the baseline changes from a strided array of structures (AoS) to a contiguous structure of arrays (SoA). Added cycles delay the Advanced eXtensible Interface (AXI) bus. (c) Speedups use verified kernels. GeLU denotes the Gaussian error linear unit. Area and delay for the four instruction extensions are estimates for lane logic in the ASAP7 and Nangate45 cell libraries. The register-transfer conversion assumes 2~GHz.}
\label{fig:rtl}
\end{figure*}

In a separate 20-MHz replay at Medium load, we measured power and distinguished drops before dispatch from those at delivery (Table~S6(b)). Each policy ran for 48,000 slots in three rotated rounds, totaling 24~s without decoding errors. All dynamic policies used the same recovery rule after a failed guard test. The dual-check runtime also checked buffer ownership.

Filtering at delivery alone and the TCM dual-check runtime both prevented stale use. The former discarded results that inference had already computed. The latter could also decline a request before dispatch if it predicted that the result would expire. The share of inference time spent on unusable results fell from $54.4\%$ to $0.3\%$.

Compared with filtering at delivery alone, the TCM dual-check runtime spent $59.6\%$ less time on inference and delivered $12.0\%$ fewer valid decisions. Table~S12 gives the total time and cost per valid decision for each policy.

With the same two age checks and ownership protocol, TCM delivered $23.1\%$ more valid decisions than DRAM over three rounds. The first round accounted for $2{,}654$ of the $3{,}141$ additional decisions (Tables~S6(c) and~S12).

The TCM dual-check runtime recorded no ownership flags or guard crossings. The PHY still missed 107 of 48,000 deadlines ($0.223\%$), compared with 195 when filtering only at delivery and 46 for the receiver alone. Their mean DC inputs lay between $10.67$ and $10.82$~W. The run ranges overlapped, leaving the effect on board power unresolved.

The result also depended on the input lifetime. At a TTL of $450~\mu$s the dual-check runtime admitted no work. Waste as a fraction of execution time is undefined in that case. Section~S-C reports the separate tests of input lifetime and initial age, together with run-to-run variability.

A shorter inference call did not always yield more valid results. In the initial Light test, inference ran faster in TCM but the receiver had a lower PHY $p99$ with DRAM. That left room for more calls in DRAM, which delivered 1,019 valid decisions against 948 in TCM (Table~S6).

At Heavy load, unguarded execution accumulated 1,998 consecutive PHY misses. The resulting $58.07$~ms PHY $p99$ includes the backlog from scheduled release. Each inference call took only $86.83~\mu$s at the median. Both dual-check policies avoided the backlog by rejecting every Heavy request, yet the receiver still missed occasional deadlines (Table~S6).

Across the initial load tests, Experiment~C recorded no decoding errors in 42,000 slots. In 16,000 dual-check slots, sequential ownership and sequence checks raised no flags. No inference call crossed its guard, yet the PHY missed 24 deadlines (Table~S6). Separate AAL counters for pre-dispatch drops and delivery discards capture this compute-versus-freshness trade-off.

\section{Vector Datapath Bounds and 6G O-RAN AAL}\label{sec:act3}

The dApp timer stops on return, yet AAL return budgets shall also cover restoring vector state. Processor simulations let us quantify register-switching overhead and test when faster arithmetic saves wall-clock time.

\subsection{The Cost of Saving Vector State}\label{sec:ara_rtl}
We isolate the cost of saving vector registers in simulations of the Ara processor from the Parallel Ultra Low Power project (Fig.~\ref{fig:rtl}). Seven RVV~1.0 configurations span register widths ($V=\mathrm{VLEN}$) from 512 to 4096 bits across eight or sixteen lanes~\cite{cavalcante2020ara,perotti2024ara2}. The cycle counts reflect Ara's in-order CVA6 core and flat level-two static memory.

Of 63 program--configuration pairs, 44 passed all checks and 19 did not (Table~S7). The failed cases include starred gather operations with numerical mismatches. Their cycle counts serve only for diagnosis and do not enter speedup comparisons.

On the 2048-bit, 16-lane build, four inference fragments alternated with four PHY bursts. Saving all 32 vector registers cost 24,162 cycles for the sequence. Reserving half the registers for each workload avoided spills and reduced the count to 22,195 (Fig.~\ref{fig:rtl}(a)). This faster transition requires both kernels to respect the register split without hardware isolation or an operating system context switch. AAL admission budgets shall therefore account for register-save cycles explicitly.

\subsection{Instruction Speedups Under Memory and Clock Constraints}

The time saved by an instruction depends on the code it replaces and the clock frequency the hardware can sustain.

The apparent gain from a packed Q15 complex multiply-accumulate instruction (\texttt{vcmac.vv}) depends on how software stores the samples. An array of structures (AoS) interleaves the real and imaginary parts of a sample. A read of one field therefore skips the other. Against this strided reference the instruction gave a $48.20\times$ speedup. A structure of arrays (SoA) lets ordinary RVV code read each field contiguously. That change to the reference alone reduced the speedup to $1.97\times$ (Table~S8).

We then injected AXI delay to test how much of the gain survived slower memory access. The Q15 speedup over contiguous software fell from $1.97\times$ to $1.06\times$ with 40 added cycles and $1.05\times$ with 100. Register transfers were particularly sensitive. At 100 added cycles, four VRF round trips took $94.5\times$ as many cycles as before. Section~S-D gives the full delay series and the assumed clock for converting cycles to time.

The tested carry-less products (\texttt{vclmul} and \texttt{vclmulh}) sped up 4-KiB CRC-24A by $8.24\times$ over software RVV. Verification covers only the \texttt{Zvbc} forms, masks and cases exercised by those kernels. The FP16 complex instruction took more than eleven times as long as contiguous software. Single-vector rotation also trailed paired shifts at every tested LDPC offset (Table~S8).

Across the seven-point $\mathrm{VLEN}$/$\mathrm{DLEN}$ sweep (Table~S7), scaling width with lane throughput and contiguous access delivered sustained gains. From 512 bits at 8 lanes to 2048 bits at 16 lanes, FP32 matrix multiplication fell $3.99\times$ to $24{,}022$ cycles. Through 4096 bits, SoA complex dots and polynomial FP16 GeLU sped up $3.99\times$ and $5.37\times$, whereas gathers moved under $2\%$. At four beats, 4096-bit matrix time rose $5.3\%$ to $25{,}299$ cycles and VRF transfers hit $538.25$ cycles.

Fewer cycles can come at the cost of a lower clock frequency. We synthesized the lane compute logic before placement in two cell libraries (Table~S9). Enabling all four instruction extensions raised mapped area by about $31\%$ in ASAP7 and $22\%$ in Nangate45. The estimated logic delay rose in ASAP7 and fell slightly in Nangate45. The estimates exclude register memory, the floating-point block \texttt{fpnew\_top}, placement, routing and power.

Execution time is cycle count divided by clock frequency. Let $S_{\mathrm{cycle}}$ be baseline cycles divided by extended cycles. At baseline and extended frequencies $f_{\mathrm{base}}$ and $f_{\mathrm{ext}}$, the extension saves time only if
\begin{equation}
S_{\mathrm{cycle}} > \frac{f_{\mathrm{base}}}{f_{\mathrm{ext}}},
\label{eq:rtl_freq_criterion}
\end{equation}
Because neither frequency is known before physical implementation, we use the combined ASAP7 delay ratio of $1.1267$ as an illustration. If the frequency ratio in~(\ref{eq:rtl_freq_criterion}) took this value, CRC and Q15 without injected delay would both run faster. With 40 or 100 extra bus cycles, the Q15 cycle gain falls below the threshold. The extended kernel would then take longer despite using fewer cycles.

In the 256--8192-bit model (Fig.~S2), scaling $\mathrm{VLEN}$ and $\mathrm{DLEN}$ together to 4096 bits lowers 40-MHz reception to $476.0~\mu$s and wide demapping to $438.4~\mu$s. Each fits one $500~\mu$s slot per core if local memory sustains $921.6$~GB/s at 1.80~GHz. Conversely, widening $\mathrm{VLEN}$ past fixed $\mathrm{DLEN}=1024$ slows single-block LDPC by $30.8\%$, and serial execution takes $914.4~\mu$s. Thus, 6G AAL discovery shall report both widths.

\begin{figure*}[t]
\centering
\includegraphics[width=\textwidth]{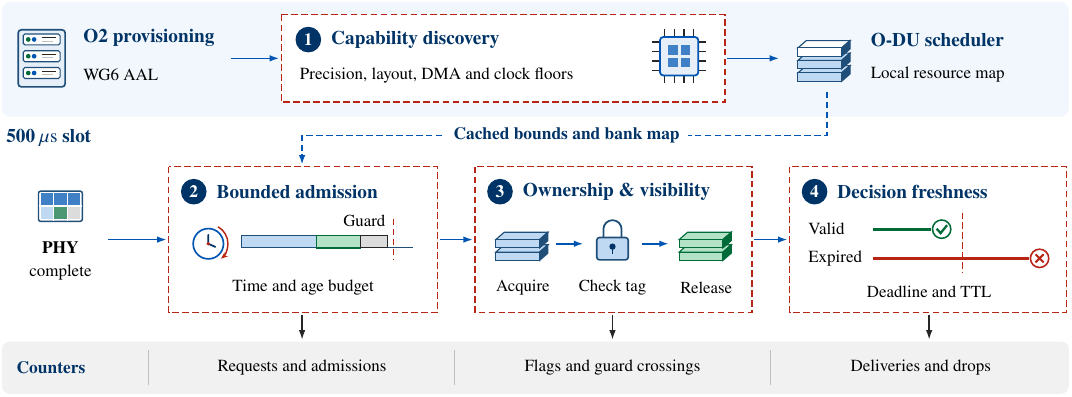}
\caption{Proposed resource sharing from the receiver to a dApp. The O-RAN distributed unit (O-DU) caches capabilities obtained through O2 cloud provisioning and WG6 discovery. Within a slot, the scheduler budgets for release and the consumer checks the buffer sequence tag and the age of the observation.}
\label{fig:lifecycle}
\end{figure*}

\begin{table*}[t]
\caption{Four Proposed O-RAN AAL Extensions and the Experiments That Motivate Them}
\label{tab:aal_extensions}
\centering
\scriptsize
\setlength{\tabcolsep}{3.5pt}
\renewcommand{\arraystretch}{1.14}
\resizebox{\textwidth}{!}{%
\begin{tabular}{>{\raggedright\arraybackslash}p{2.9cm}>{\raggedright\arraybackslash}p{2.6cm}>{\raggedright\arraybackslash}p{4.8cm}>{\raggedright\arraybackslash}p{5.5cm}}
\toprule
\textbf{Proposed extension} & \textbf{Where it applies} & \textbf{Information and action} & \textbf{Test results and limits} \\
\midrule
Capability discovery & WG6 AAL discovery~\cite{oranAalApi} and O2 provisioning~\cite{oranWg6O2} & Record supported layouts, precision, $\mathrm{VLEN}$/$\mathrm{DLEN}$ width, reachable memory, DMA paths and clock floors. & Copy time varied by bank. At a 2.0-GHz uncore floor, 0/5{,}760 sparse baseline requests exceeded $300~\mu$s. IME-2 required packing for the demapper. \\
\addlinespace[1.5pt]
Bounded admission & Local O-DU scheduler & Reserve time for the work and for returning the core before the guard. & dApp calls stayed within the guard in Experiment B. Dual-Check rejected all Heavy requests in C. Certified bounds remain open. \\
\addlinespace[1.5pt]
Ownership and visibility & AAL buffers, DMA and TCM & Publish a sequence tag on release. Check it on acquisition and make writes visible to the next reader. & In 16{,}000 dual-check slots, sequential access raised no ownership flags. We saw no guard crossings and 24 PHY misses. Concurrent writers remain untested. \\
\addlinespace[1.5pt]
Decision freshness & dApp~\cite{ngrgDapps2026} and O-DU telemetry & Pass the observation time and lifetime. Count rejections before dispatch separately from discards at delivery. & The simulated consumer would have used 968 stale decisions under Dynamic Admission and none under Dual-Check in 2{,}000 Medium slots. Over 48{,}000 slots per policy, filtering at delivery alone used $2.48\times$ the TCM dual-check runtime's total AI time. \\
\bottomrule
\end{tabular}%
}
\end{table*}

Planar matrix inputs from local memory and a two-register cyclic extract for LDPC~\cite{knopp2026chengdu} merit testing because both reduce residual data movement. For 6G AAL discovery, any advertised cycle bound shall declare its required data layout and sustainable clock rate.

\subsection{Proposed Extensions to the O-RAN AAL}\label{sec:aal_extensions}
We propose separating the capabilities set at configuration time from the information that travels with each request (Fig.~\ref{fig:lifecycle}). Table~\ref{tab:aal_extensions} connects the proposed extensions to WG6 discovery~\cite{oranAalApi}, O2 cloud provisioning~\cite{oranWg6O2} and dApp interfaces~\cite{ngrgDapps2026}. We tested local scheduling and buffer management on K3. O-RAN conformance remains untested.

The O-DU would cache a map of the memory banks each engine can reach, including which banks are local to which cores. The K3 copy tests show why this distinction matters. Supported layouts and precision tell the scheduler when to allow for repacking. The Xeon measurements also tie each timing estimate to a core and interconnect frequency.

For each request, the scheduler needs a return deadline for the core. With $u$ elapsed since slot release, the scheduler budgets $\tau_{\max}$ for one unit of work (a tile). Pending writes ($C_{\mathrm{drain}}$), arbitration ($C_{\mathrm{arb}}$) and scheduling jitter ($J_{\max}$) also consume time. Given certified upper bounds, the scheduler can ensure release by $T_{\mathrm{guard}}$ if
\begin{equation}
u + \tau_{\max} + C_{\mathrm{drain}} + C_{\mathrm{arb}} + J_{\max} \le T_{\mathrm{guard}},
\label{eq:admission_guard}
\end{equation}
When live registers require saving, the execution budget includes that work, as in the Ara simulations. The K3 runtime uses recent execution and release times plus a margin, so it offers no worst-case guarantee.

A core can become available before the buffer it needs. The producer publishes the sequence tag with the buffer when its writes are complete. The consumer acquires the buffer atomically and checks that tag. On noncoherent TCM, synchronization and cache maintenance shall also make the data visible to the next CPU, vector core or DMA reader.

Even a matching sequence tag can carry a decision whose input has expired. The request shall carry the observation timestamp, deadline, TTL and action on expiry. The scheduler can use predicted age to avoid wasted work, but the consumer shall check actual age at delivery. Separate counters distinguish requests declined before dispatch from results computed and discarded at delivery.

\FloatBarrier
\section{Conclusions and Future Work}\label{sec:conclusion}

This work explored 6G O-RAN AAL architecture for shared RAN and edge-AI silicon. Across five partitions, completion callbacks mask host soft-bit preparation, interconnect clock floors and pipelined core retention. Standalone K3 sustained 40-MHz reception at 14.86~W, whereas GPU pooling beat it per cell only above 16 cells.

Wider vector engines pay off when lane throughput, contiguous layouts and local memory scale together. On two K3 boards, banked TCM and layered decoding reversed core rankings and isolated radio tails from DRAM. Matched $\mathrm{VLEN}$/$\mathrm{DLEN}$ scaling brings reception and demapping under $500~\mu$s per core, whereas bus delay and register saves erode isolated extensions.

Shared 20-MHz replays show that core-return guards protect radio deadlines yet allow stale control. Four 6G O-RAN AAL extensions address discovery, bounded admission, sequence-tagged ownership and two-stage freshness. On K3, Dual-Check eliminated stale use without TCM ownership flags, cutting AI time by $59.6\%$ with $12.0\%$ fewer valid deliveries than delivery filtering alone.

Future work will test these extensions in live O-DU dApp loops and WG6 conformance suites. Concurrent-writer ownership, certified return bounds and sub-slot power telemetry will complete shared-silicon evaluation.

\FloatBarrier
{\linespread{0.88}\selectfont
\IEEEtriggeratref{24}
\bibliographystyle{IEEEtran}
\bibliography{refs_plain}}

\clearpage
\onecolumn


\section*{Supplementary material}

# RAN/Edge-AI Shared Silicon: PHY Co-Design for the 6G O-RAN AAL


Hao Xu, *Member, IEEE* (Tongji University) · Raymond Knopp, *Fellow, IEEE* (EURECOM)
Luhan Wang, *Member, IEEE* (Beijing University of Posts and Telecommunications) · Chih-Lin I, *Life Fellow, IEEE* (China Mobile Research Institute)


## Section S-A Receiver Platforms and Measurement Methods

Table S1 shows where five open radio access network (O-RAN) designs run physical-layer (PHY) processing and artificial intelligence (AI). The measurements span three testbeds. The software benchmarks cover seven programmable engines on six hosts, including two types of K3 core, four x86 central processing units (CPUs) and one graphics processing unit (GPU). Intel vRAN Boost v2 (VRB2) is a separate fixed accelerator for virtualized RAN (vRAN).

We used two branches of OpenAirInterface (OAI) on RISC-V. The Duranta branch ran on a second K3 for the comparison in Table S4. Cai *et al.* [1] describe related work. EURECOM supplied the original OAI port [2] and the IQ-9075 reference. In Tokyo, the single-layer IQ-9075 uplink peaked at 85 Mb/s and averaged 73 Mb/s over 100 s. Two-layer operation was still in progress [3, slides 12, 19, 22].

**Table S1.** Five receiver partitions (P1–P5) and their power measurement boundaries

The Acceleration Abstraction Layer (AAL) lets a host submit work such as forward error correction (FEC) to an engine. Fast Fourier transforms (FFTs) can also be offloaded. P1 uses the RISC-V Vector extension (RVV) and tightly coupled memory (TCM). P3 offloads low-density parity-check (LDPC) decoding. Intel Advanced Vector Extensions (AVX) operate on vectors and Advanced Matrix Extensions (AMX) on tiles. FP16 denotes 16-bit floating point. DDR5 is double-data-rate memory. LPDDR5 and GDDR7 are its low-power and graphics counterparts.

| Partition | Platform | Stage ownership | Compute resources | Memory and transfers | Power scope |
|---|---|---|---|---|---|
| **P1.** Shared vector cores | SpacemiT K3, 8×X100 and 8×A100 | Upper PHY, FEC and AI on one chip | X100 (2.2 GHz, 256-bit RVV), A100 (1.8 GHz, 1024-bit RVV), FP16 matrix unit IME-2 | 3 MiB noncoherent TCM, 8 × 384 KiB banks, direct memory access (DMA), LPDDR5 | Measured direct current (DC) input at 40 and 20 MHz (K3-M). Low (K3-L) and high (K3-H) are assumed. |
| **P2.** Host CPU | Core i5-14400F, Zen 4 7960X, 2×Xeon 6530 (64 cores), Xeon 6 Granite Rapids-D | All stages on the host | 256-bit AVX2 (4.9 GHz), 512-bit AVX-512 (5.1 GHz), 512-bit AVX512-FP16 and matrix unit AMX (2.1–3.5 GHz) | Coherent level-one data, level-two and last-level caches, host DDR5-4800 | Package only, via Running Average Power Limit (RAPL) counters |
| **P3.** Look-aside | Xeon 6 with integrated VRB2 | Host submits uplink FEC and FFT via baseband device queues | Fixed LDPC logic, 3 FFT engines, AVX-512 host and 2 polling threads | 512 KiB queue memory (ARAM), 63.5 KiB bypassed FFT lookup table, DDR5-4800 host buffers | Package RAPL includes transmission and channel simulation |
| **P4.** Inline GPU | NVIDIA RTX 5090, CUDA software graph, Multi-Process Service (MPS) | Inline upper PHY, no hardware partitioning | 170 streaming multiprocessors at 2.8–2.9 GHz, FP16 tensor cores and PCI Express link | 100 KiB shared per multiprocessor (99 KiB per block by request), GDDR7 peak 1.792 TB/s | Card reading plus assumed 50 W host package |
| **P5.** Arm board | Qualcomm IQ-9075, EURECOM reference | Arm transmits, Adreno receives, Hexagon handles FEC | 8×A78C (Neon FP16), Adreno 663 and two 1024-bit Hexagon vector extensions (HVX) | Coherent zero-copy CPU–GPU memory and Hexagon vector TCM | Board estimate [2, slide 7]. Hexagon Matrix Extension (HMX) idle. |

These profiles describe stage ownership and imply no certification. K3-A100 supports vector half precision (`Zvfh`), bit operations (`Zvbb`) and carry-less multiplication (`Zvbc`). DMA uses `/dev/ai_dma`. In P3, the Data Plane Development Kit (DPDK) baseband device (BBDEV) interface handles physical uplink shared channel (PUSCH) decoding via `AAL_PUSCH_FEC`. In P4, `AAL_UPLINK_High-PHY` places upper PHY processing inline. NVIDIA CUDA executes groups of threads under one instruction. P5 uses Open Computing Language (OpenCL) and FastRPC remote calls.

Xeon 6 has 2 MiB of coherent level-two cache, 80 MiB of level-three cache and DDR5-4800 memory (28.4 GB/s). Its FFT path uses two polling threads and spends about 100 $\mu$s packing and recombining data. K3 needs no external host. These tests leave 100-MHz K3 operation open.

### Single requests and bursts (T1 and T2)

T1 compares planar Bailey transforms [4] with the single-precision Fastest Fourier Transform in the West library (`FFTW3f`). Lengths 1K, 2K and 4K denote 1,024, 2,048 and 4,096 points. The x86 FP16 error was 4–5 least significant bits. The 16-KiB cyclic redundancy check (CRC-24A) and bytewise DMA checks found no errors.

| | **K3-A100, per symbol** | | | **A100, 14 symbols** | | **X100, per symbol** | | **Bailey accuracy** |
|---|---|---|---|---|---|---|---|---|
| Length | Portable ($\mu$s) | Bailey ($\mu$s) | Speedup | Portable ($\mu$s) | Bailey ($\mu$s) | RVV 256 ($\mu$s) | Scalar ($\mu$s) | Signal/quantization noise (dB) |
| 1K | 30.58 | 7.08 | 4.32× | 425.65 | 96.79 | 11.67 | 47.46 | 78.47 |
| 2K | 74.66 | 15.92 | 4.69× | 1,042.40 | 219.28 | 25.58 | 99.20 | 78.29 |
| 4K | 193.37 | 29.00 | 6.67× | 2,713.36 | 420.14 | 63.33 | 206.66 | 78.20 |

Symbol processing uses 273 physical resource blocks (PRBs), 256-point quadrature amplitude modulation (256QAM) and minimum mean-square error (MMSE) equalization. Test T2 decodes base graph 1 (BG1) with lifting size $Z = 32$ to 384 in $I = 4, 5$ or 8 sweeps per code block (CB). At $Z = 384$, each CB holds $K = 8{,}448$ systematic bits at rate $R = 1/3$. Clocks are in GHz, times in $\mu$s and $B$ counts requests per batch.

| | | **14-symbol FFT** | | **273 PRBs, 12 symbols** | | **16-KiB CRC** | **1 CB, BG1** ($I = 8$) | | **Burst / reference** |
|---|---|---|---|---|---|---|---|---|---|
| **Paradigm** | **Platform (Mode)** | **14×1K** | **14×4K** | **256QAM** | **4×4 MMSE** | **CRC-24A** | $Z = 32$ | $Z = 384$ | **($Z = 384$, $\mu$s/CB)** |
| **P1.** K3 CPU | K3-X100 (2.2, 256 bits) | 162.49 | 885.37 | 383.10 | 359.36 | 2.35 | 104.16 | 1,192.39 | 595.8[a] |
| **P2.** x86 CPU | Core i5-14400F (4.9, AVX2) | 18.40 | 95.38 | 48.22 | 43.91 | 0.45 | 18.21 | 139.19 | 40.2[b] |
| | Zen 4 7960X (5.1, AVX-512) | 8.48 | 44.87 | 41.41 | **21.41** | 0.43 | **15.73** | **94.45** | 32.5[b] |
| | 2×Xeon 6530 (2.1 base[e], FP16) | 10.55 | 59.49 | 55.99 | 59.27 | 0.73 | 30.09 | 166.64 | 59.8[b] |
| | **Xeon 6 (3.5, 512-bit FP16)** | **6.63** | 38.40 | 35.05 | 37.12 | **0.42** | 23.81 | 148.42 | 43.6[b] |
| **P1.** Wide+TCM | **K3-A100 (1.8, local TCM)** | 96.79 | 420.14 | 126.16 | 192.20 | 2.50 | 250.99[c] | 637.88[c] | 181.3/51.8[c] |
| **P4.** GPU | **RTX 5090 (Pinned round trip, $B = 1$)** | 19.86 | **23.53** | **24.55** | 74.66 | 15.18 | 133.10 | 133.09 | 13.59/1.31[d] |

**P5. EURECOM Qualcomm IQ-9075. Separate Chengdu stage benchmarks [2, slides 13, 20] at different loads.**

| | | |
|---|---|---|
| Adreno, two-layer symbols, 980 $\mu$s | HVX, $I = 4$ incl. FastRPC, 232 $\mu$s/CB | Dual HVX, 940/1,530 $\mu$s/slot |

Only the last column reports amortized burst costs. Core and sweep counts vary, so those values cannot predict how long one request takes to return.

[a] Single K3-X100 core at 1.80 GHz, 6 dB, flooding limit $I = 4$. This is a single-block reference. [b] Four x86 cores, 11 CBs, $I = 8$. [c] K3-A100 uses four cores for 11 CBs at $I = 8$ and eight cores for eight CBs at $I = 4$ and 3 dB, respectively. [d] RTX 5090 times include transfers for 11 and 1,024 CBs, respectively. The latter kernel alone takes 0.81 $\mu$s/CB. [e] Xeon 6530 ran at 2.1 GHz base on FFT/MMSE and 2.68–2.70 GHz effective turbo on 1-CB LDPC.

P5 uses 273 PRBs and four receive antennas. The two-layer Adreno test used 256QAM at 30 dB with channel estimation on Arm. One HVX processor decoded BG1 at $K' = 8{,}448$ input bits, rate 1/3 and 3 dB. Two processors at 35 dB decoded 30 blocks per slot for one layer and 59 for two. These timings cover different loads and cannot be added.

### What each power reading covers

An uncalibrated FNIRSI FNB58 meter sent a Universal Serial Bus (USB) report every 40 ms. Each report averaged four 10-ms voltage–current products. We trimmed one second from each end and integrated the reports by the trapezoidal rule using host timestamps. Some USB current may have bypassed the meter.

K3 drew 14.84–14.92 W at 40 MHz (mean 14.86 W), including idle power and peripherals. The meter also tracked 20-MHz runs with an inference cutoff. Server readings exclude chassis, conversion, cooling, host memory and fronthaul optics. IQ-9075 power comes from the Chengdu estimate [2, slide 7].

## Section S-B Host Processing, Memory Service and Deployment Power

### Timing a sparse 100-MHz request (T5)

T5 starts when in-phase and quadrature (I/Q) samples become available and ends when the receiver returns. The fixed 100-MHz input uses 40 dB, 273 PRBs, one layer, four receive antennas and modulation and coding scheme 27 ($Q_m = 8$ bits per symbol). Each transport block contains $C = 34$ BG1 blocks at $Z = 384$ with up to eight sweeps. Each process recorded 0/200 transport-block CRC errors and 0/60,278,400 rate-matched bit errors.

The earlier AVX2 receiver with FEC offload took a median 1.26 ms over 100 requests excluding FFT. The tuned four-core receiver uses FP16 and writes directly to the hybrid automatic repeat request (HARQ) buffer. It submits 14 orthogonal frequency-division multiplexing (OFDM) symbols in two batches of seven (7+7, symbols 0–6 and 7–13) before recombining the first.

Two descriptors per symbol give 28 FFT operations per slot. Each slot also needs 34 LDPC encodes and 34 decodes. The 200 slots (20 warmups and 180 timed requests) yield 19,200 BBDEV operations. Rate matching yields $273 \times 138 \times 8 = 301{,}392$ coded bits per slot. Each CB holds $K = 22Z$ systematic bits.

$p50$, $p95$ and $p99$ denote the median, 95th and 99th percentiles. In panel B, 7+7, 6+8 and 8+6 count FFT symbols. Within the first batch, 1+6 prioritizes the demodulation reference signal (DMRS) in symbol 0. The 17+17 split counts code blocks. Panel C follows one call, including preparation of log-likelihood ratios (LLRs).

**Panel A. Same 100-MHz I/Q, Host CPU FP16 FFT vs. VRB2 Hardware FFT (4 Physical Cores, 720 Timed Requests/Row, VRB2 LDPC Active)**

| FFT Path & Recombination | Clock | $p50$ ($\mu$s) | $p95$ ($\mu$s) | $p99$ ($\mu$s) | Max ($\mu$s) | $\leq 300$ $\mu$s | $\leq 500$ $\mu$s | Package (W) |
|---|---|---|---|---|---|---|---|---|
| CPU FP16 FFT (4 cores, by symbol) | 2.3 GHz | 383.57 | 495.96 | 503.78 | 517.18 | 0/720 | 704/720 | 27.66 |
| VRB2 FFT + radix-4 recombination | 2.3 GHz | 370.34 | 449.05 | 525.02 | 693.83 | 0/720 | 690/720 | 34.94 |
| CPU FP16 FFT (4 cores, by symbol) | 3.5 GHz | 341.74 | 446.77 | 460.68 | 469.63 | 0/720 | 720/720 | **30.74** |
| VRB2 FFT + radix-4 recombination | 3.5 GHz | **291.51** | **331.71** | **413.85** | 580.15 | 611/720 | 717/720 | 39.00 |

**Panel B. End-to-End 100-MHz Tail Across Overlapped FFT Splits & Fine-Grained Consumption (3.5 GHz, 1,440 Requests/Row)**

| Path Variant | Clock | $p50$ ($\mu$s) | $p95$ ($\mu$s) | $p99$ ($\mu$s) | Max ($\mu$s) | $\leq 250$ $\mu$s | $> 300$ $\mu$s | Package (W) |
|---|---|---|---|---|---|---|---|---|
| Baseline 7+7 path | 3.5 GHz | 244.67 | 289.69 | 344.93 | 484.82 | 1,099/1,440 | 49/1,440 | – |
| **Optimized 7+7 (confirmed)** | **3.5 GHz** | **225.27** | **240.20** | **298.62** | **387.87** | **1,389/1,440** | **14/1,440** | **39.23** |
| Optimized 6+8 | 3.5 GHz | 221.43 | 260.33 | 345.39 | 440.42 | 1,355/1,440 | 22/1,440 | – |
| Optimized 8+6 | 3.5 GHz | 230.10 | 272.83 | 359.29 | 447.64 | 1,331/1,440 | 37/1,440 | – |
| DMRS-first (1+6) + early CB delivery[a] | 3.5 GHz | **209.00** | 243.73 | 304.48 | 865.62 | – | 17/1,440 | 39.29 |
| DMRS-first + 17+17 split LDPC[b] | 3.5 GHz | 226.59 | 257.59 | 333.25 | 435.94 | – | 21/1,440 | – |

**Panel C. Nested Same-Request AAL Call Breakdown (Independent Percentiles, $C = 34$ BG1 $Z = 384$ Code Blocks)**

| AAL Sub-Stage | Owner | $p50$ ($\mu$s) | $p95$ ($\mu$s) | $p99$ ($\mu$s) | Stage Attribution |
|---|---|---|---|---|---|
| Entry to lock | Host | 0.09 | 0.35 | 0.64 | Host synchronization |
| Buffer preparation | Host | 2.91 | 3.85 | 8.44 | Host buffer and descriptor setup |
| LLR scaling and queue setup | Host | 22.06 | 28.01 | 29.58 | Host-side quantization and queue packing |
| Submit to last completion | Host/VRB2 | 22.23 | 29.98 | 34.65 | Host-observed FEC burst (0.65 $\mu$s/CB) |
| Result delivery and release | Host | 9.12 | 12.87 | 14.13 | Host dequeue and output writeback |
| **Full AAL call (nested total)** | **Mixed** | **57.79** | **67.78** | **78.56** | **Full call $1.70$ $\mu$s/CB (median diff. $35.56$ $\mu$s = $1.60\times$ burst)** |

Panel A reports medians of four run percentiles. Counts and maxima span 720 requests. Panel B pools eight runs of 180 requests. The stage percentiles in C are independent and cannot be summed.

[a] The host handles symbol 0 as soon as both descriptors return and the other six after the first batch completes. In an independent eight-round verification test the same-window 7+7 prefetch baseline gave $p50/p95/p99 = 223.30/256.63/378.09$ $\mu$s, 29/1,440 above 300 $\mu$s and a 443.28 $\mu$s maximum. The combined path cut exposed wait from 10.84 to 0.94 $\mu$s and delivered 95.8% of 54,400 CBs (including warmup) before final dequeue. One of 1,440 requests in each arm exceeded 500 $\mu$s, warm at 865.62 $\mu$s and cold at 1,177.45 $\mu$s.

[b] A separate eight-round verification test used one 34-CB batch as the reference ($p50/p95/p99 = 209.88/243.16/301.38$ $\mu$s, 15/1,440 over 300 $\mu$s). Scaling and submitting two batches of 17 raised queue calls on four cores from 600 to 800 per 200 slots and worsened both tails.

### Warm and cold inputs in independent verification runs

Nine windows held $528 \times 180 = 95{,}040$ records of 180 distinct timed I/Q inputs. Eight processes per arm replayed them, evicting only cold inputs before timing. Tuning eliminated 666.25 KiB of stores per slot in both arms at similar package power. Store counts and measured traffic differ.

We required unchanged decoding quality and $p99 \leq 190$ $\mu$s per round and overall. All eight warm rounds met the target (185.83 $\mu$s pooled) and no cold round did (198.07 $\mu$s pooled). All requests took at most 300 $\mu$s. Earlier tests gave a warm $p99$ of 190.14 $\mu$s and an unexplained 2.077 ms outlier (1.92 ms before FFT submission). A 21.0 $\mu$s packing preemption was separate.

### Memory-service sensitivity model

Cold I/Q generated 17.8 times the median host read traffic of warm I/Q. Let $s$ be the fraction of stage time $d$ exposed to memory service after accounting for slack in the second FFT batch. At relative service rate $r$, the stage takes $d_r = (1 - s)d + sd/r$. Halving $r$ doubles only the exposed part.

With full exposure, DDR5-3200 adds 21.2 $\mu$s to modeled cold $p95$ and 1.86 $\mu$s to warm $p95$. At 25% exposure for FFT and LDPC, halving local memory speed adds 13.1 $\mu$s to warm $p95$. The bypassed lookup table adds zero.

### Separate 20-MHz OAI FEC offload

In three runs, FEC offload cut mean $p95$ from 625.72 to 88.75 $\mu$s. The host retained symbol processing and inference. Bandwidth and aggregation differ from T5.

## Measured clock changes and modeled memory rates

In Table S2, the 7+7 sweep measures how the cache interconnect (uncore) frequency affects service at fixed core speed with one DDR5-4800 module. The model varies one memory rate at a time, either host memory or local random-access memory (RAM) on the fixed accelerator (eASIC). Fig. S1 compares both with the independent verification runs [5,6].

**Table S2.** Xeon 6 and VRB2. Measured clock sweep, modeled memory service, memory inventory and independent verification

Panel B gives median reads and writes (R/W) at the integrated memory controller (IMC). MT/s means million transfers per second. Rate percentages scale nominal service. Exposure gives the share of stage time affected. Panel C identifies the PCI Express physical function (PF) and virtual function (VF). Panel D reports warm and cold requests separately.

**Panel A. Package Uncore / Cache-Interconnect Frequency Floor (Second Run, 7+7 Prefetch, DDR5-4800, 1,440 Requests/Row)**

| I/Q Cache State | Uncore Domain-0 Policy | Method | $p50$ ($\mu$s) | $p95$ ($\mu$s) | $p99$ ($\mu$s) | Max ($\mu$s) | $> 300$ $\mu$s | Package (W) |
|---|---|---|---|---|---|---|---|---|
| Warm cache | Auto 0.8–2.3 GHz | Measured | 209.74 | 236.04 | 287.35 | 428.18 | 12/1,440 | 39.53 |
| | **Floor** 2.0 **GHz** | **Measured** | **188.03** | **195.17** | **200.04** | **221.98** | **0/1,440** | **42.03** |
| | Fixed 2.3 GHz | Measured | 175.17 | 183.75 | 187.41 | 203.74 | 0/1,440 | 46.72 |
| Cold I/Q | Auto 0.8–2.3 GHz | Measured | 204.35 | 247.63 | 316.41 | 350.76 | 20/1,440 | 39.52 |
| | **Floor** 2.0 **GHz** | **Measured** | **186.97** | **220.84** | **226.60** | **232.79** | **0/1,440** | **42.10** |
| | Fixed 2.3 GHz | Measured | 176.32 | 184.05 | 190.46 | 228.48 | 0/1,440 | 46.78 |

**Panel B. Modeled Host DDR5 Rates (Fixed eASIC) vs. eASIC Local RAM Rates (Fixed Host DDR5-4800, Auto Uncore, 1,440 Slots)**

| I/Q Cache State | Memory Domain & Scenario | Method | $p50$ ($\mu$s) | $p95$ ($\mu$s) | $p99$ ($\mu$s) | Max ($\mu$s) | $> 300$ $\mu$s | Package (W) |
|---|---|---|---|---|---|---|---|---|
| Warm cache | Baseline DDR5-4800 / eASIC 100% | Measured | 223.80 | 255.98 | 328.84 | 440.92 | 19/1,440 | 39.25 |
| (0.059/0.036 MB | Host DDR5-4000 / 3200 MT/s (100% exposed) | Modeled | 224.54 / 225.60 | 256.67 / 257.84 | 329.49 / 330.46 | 441.44 / 442.22 | 20 / 21 | – |
| IMC R/W median) | eASIC RAM 125% / 75% (25% FFT & LDPC) | Modeled | 221.18 / 228.20 | 253.36 / 260.35 | 327.74 / 331.81 | 439.83 / 442.72 | 19 / 21 | – |
| | eASIC RAM 50% (Bypassed lookup table, 0%) | Modeled | 223.80 | 255.98 | 328.84 | 440.92 | 19/1,440 | – |
| | eASIC RAM 50% (LDPC-only / FFT-only, 25%) | Modeled | 229.26 / 231.57 | 261.49 / 263.77 | 334.30 / 335.30 | 446.34 / 443.66 | 23 / 30 | – |
| | **eASIC RAM 50% (Both 25% / Both 50%)** | Modeled | 237.05 / 250.51 | **269.09 / 282.92** | 340.77 / 362.97 | 449.09 / 463.81 | **33 / 46** | – |
| Cold I/Q | Baseline DDR5-4800 / eASIC 100% | Measured | 216.15 | 262.09 | 339.15 | 409.87 | 35/1,440 | 39.23 |
| (1.048/0.043 MB | Host DDR5-4000 / 3200 MT/s (50% exposed) | Modeled | 220.26 / 226.46 | 266.33 / 272.45 | 343.11 / 349.05 | 413.98 / 420.14 | 40 / 45 | – |
| IMC R/W median) | **Host DDR5-4000 / 3200 MT/s (100% exposed)** | Modeled | 224.41 / 236.62 | **270.44 / 283.30** | 347.07 / 358.96 | 418.08 / 430.41 | **42 / 53** | – |
| | eASIC RAM 75% / 50% (25% FFT & LDPC) | Modeled | 220.00 / 227.74 | 265.84 / 273.34 | 341.00 / 348.56 | 411.76 / 415.55 | 38 / 46 | – |

**Panel C. Verified On-Board VRB2 Dedicated RAM & Host Coherent Memory Inventory (`PF 8086:57c2`, `VF 8086:57c3` [5,6])**

| Memory Structure | Verified Capacity / Specification | Role in 7+7 Path & Disclosure Boundary |
|---|---|---|
| Queue Manager ARAM | 512 KiB static capacity (131,072 × 4-B words) | Shared FFT/LDPC descriptor queues, port width & live stalls unexposed |
| FFT Window-Coeff RAM | 16 windows × 7 lengths = 32,512 `int16` (63.5 KiB) | 3 FFT engines, `WINDOWING_BYPASS` active → 0 $\mu$s scaling delta |
| FFT Work / LDPC working RAM | Capacity, banking, clock and bandwidth undisclosed | Batch-2 FFT completes early in 1,440/1,440 warm slots (15.38 $\mu$s slack) |
| FFT DMA buffers & HARQ | Host coherent DDR5-4800 (16-GB module) | 6,800 CBs per process hit coherent HARQ direct writeback, host-side domain |

**Panel D. Independent Verification Runs Under Warm and Cold I/Q Conditions** (2.0-GHz uncore floor, four cores at 3.5 GHz, 1,440 requests/arm)

| I/Q Cache State | Path Variant | $\leq 190$ $\mu$s | $p50$ ($\mu$s) | $p95$ ($\mu$s) | $p99$ ($\mu$s) | Max ($\mu$s) | $> 300$ $\mu$s (rounds $\leq 190$) | Package (W) |
|---|---|---|---|---|---|---|---|---|
| Warm cache | Baseline 7+7 (2.0-GHz floor) | 1,061/1,440 | 187.52 | 195.19 | 200.46 | 233.18 | 0/1,440 (0/8) | 41.86 |
| | **Optimized host path** | **1,435/1,440** | **174.97** | **181.71** | **185.83** | **206.60** | **0/1,440 (8/8)** | **41.85** |
| Cold I/Q | Two-batch write elision | 1,312/1,440 | 180.82 | 206.50 | 213.31 | 333.42 | 1/1,440 (0/8) | 42.04 |
| | **Optimized host path** | **1,349/1,440** | **175.28** | **191.62** | **198.07** | **241.25** | **0/1,440 (0/8)** | **41.93** |

The 7+7 split sends two seven-symbol batches. Panel A repeats the baseline sweep. Across two runs, the 2.0-GHz floor held all 2,880 warm and 2,880 cold requests to at most 243.372 $\mu$s. In panel D the parenthesized count gives rounds with $p99 \leq 190$ $\mu$s. Each arm checks 1,600 transport blocks including warmup.

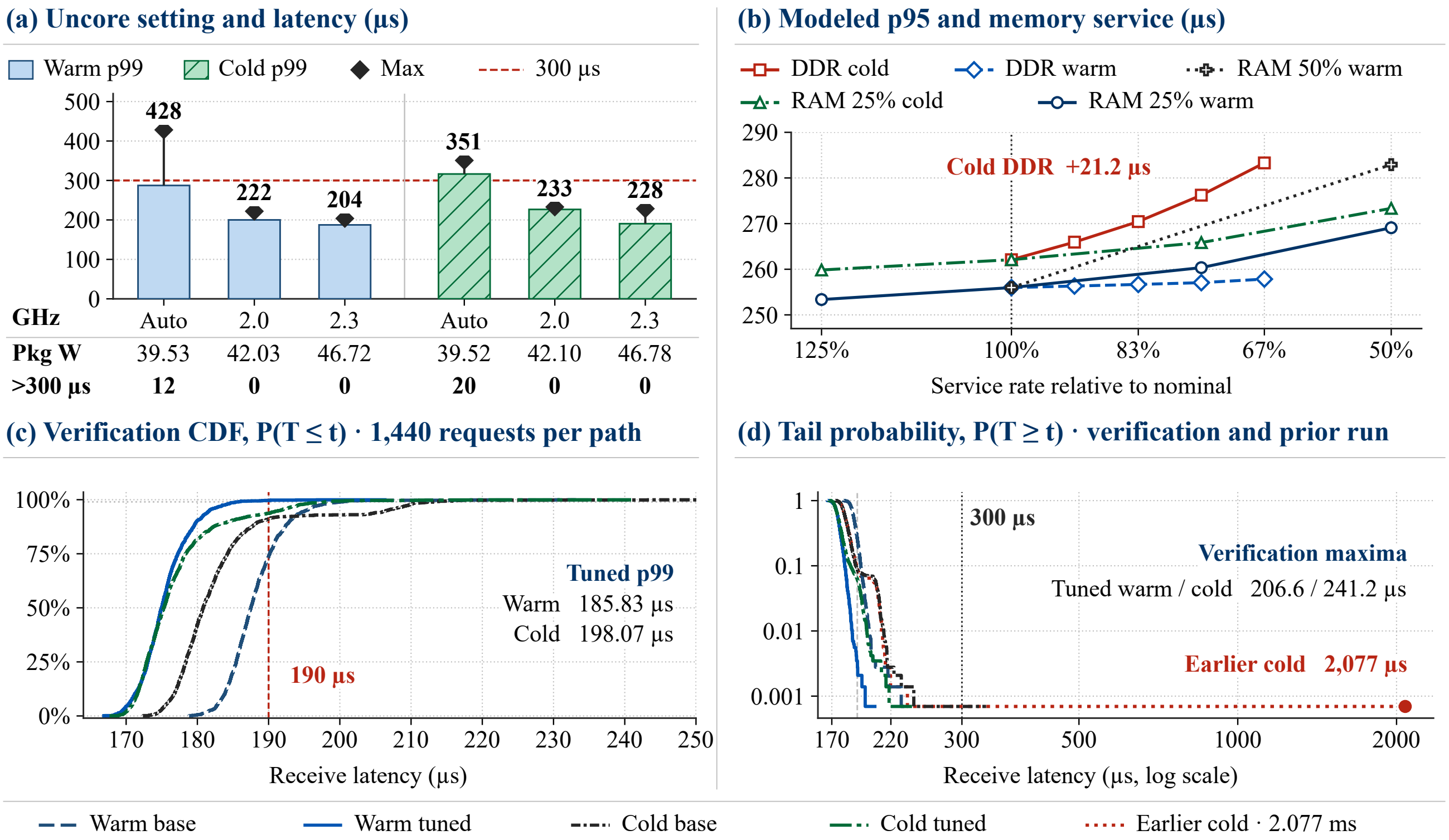


**Fig. S1.** Sparse 100-MHz service on Xeon 6 and VRB2. (a) Measured interconnect sweep. Pkg denotes package power. (b) Modeled host (DDR) and accelerator (RAM) memory rates. For latency $T$ and threshold $t$, (c) shows the cumulative distribution function (CDF), the fraction with $T \leq t$. Panel (d) shows the fraction with $T \geq t$. Each verification arm includes 1,440 requests. The earlier 2.077 ms event appears separately.

## Aggregate bandwidth and power boundaries

Table S3 normalizes power by nominal bandwidth $F$. Equal bandwidth need not yield equal delivered bit rates.

**Table S3.** Power and power per unit bandwidth (W and W/MHz). Bold marks readings and italics mark estimates. C counts cores and S counts sockets.

| **Partition & Mode** | **Hardware Combination** | **20 MHz** (1×20) | **40 MHz** (1×40) | **100 MHz** (aggregate) | **200 MHz** (5×40) | **640 MHz** (16×40) | **1,280 MHz** (32×40) | **2,560 MHz** (64×40) |
|---|---|---|---|---|---|---|---|---|
| **P1** Unified Inline | K3 Metered DC (`K3-M`, FNB58)[a] | **10.70 / 0.535** | **14.86 / 0.372** | – | – | – | – | – |
| (replication) | K3 Scenario Low (`K3-L`, 8.5 W/board)[a] | *8.5 / 0.425* | *8.5 / 0.213* | *25.5 / 0.255* | *42.5 / 0.213* | *136.0 / 0.213* | *272.0 / 0.213* | *544.0 / 0.213* |
| | K3 Scenario High (`K3-H`, 17.0 W/board)[a] | *17.0 / 0.850* | *17.0 / 0.425* | *51.0 / 0.510* | *85.0 / 0.425* | *272.0 / 0.425* | *544.0 / 0.425* | *1,088 / 0.425* |
| **P2** Software receiver | Xeon 6 (20C FP16)[b] | *24.7 / 1.235* | **29.4 / 0.735** | *43.6 / 0.436* | *67.4 / 0.337* | *231.6 / 0.362* | *443.3 / 0.346* | *866.7 / 0.339* |
| (Zero Offload) | 2×Xeon 6530 (64C 2S)[b] | *69.5 / 3.475* | *75.0 / 1.875* | *91.5 / 0.915* | *119.0 / 0.595* | *240.0 / 0.375* | *480.0 / 0.375* | *960.0 / 0.375* |
| **P3a** FEC-Only AAL | Xeon 6 CPU-FFT + VRB2 LDPC[c] | *26.4 / 1.320* | *27.5 / 0.688* | **30.74 / 0.307** | *41.6 / 0.208* | *155.5 / 0.243* | *280.3 / 0.219* | *540.5 / 0.211* |
| **P3b** FFT and FEC | Xeon 6 + VRB2 FFT + LDPC[c] | *38.6 / 1.930* | *39.2 / 0.980* | **39.23 / 0.392** | *41.0 / 0.205* | *162.2 / 0.253* | *285.2 / 0.223* | *531.2 / 0.208* |
| **P3c** Stock AVX2 Host | Stock AVX2 Host + VRB2 FEC | – | **39.6 / 0.990** | Fails 500 $\mu$s | Fails 500 $\mu$s | – | – | – |
| **P4a** Inline GPU | RTX 5090 MPS (+50 W host)[d] | – | *126.6 / 3.164* | *132.0 / 1.320* | *141.1 / 0.706* | *174.9 / 0.273* | *213.9 / 0.167* | *225.6 / 0.088* |
| **P4b** Inline GPU | RTX 5090 MPS (Card-Only)[d] | – | **76.6 / 1.914** | *82.0 / 0.820* | *91.1 / 0.456* | **124.9 / 0.195** | **163.9 / 0.128** | **175.6 / 0.069** |
| **P5** Hybrid Arm board | Qualcomm IQ-9075 (EURECOM)[e] | – | – | *≈25 / 0.250* | – | – | – | – |

The label $n \times 40$ means $n$ cells of 40 MHz. Replication estimates aggregate capacity across cells, leaving single-carrier support open. Board, card and package estimates exclude server chassis, supplies, fans, host memory and fronthaul optics.

[a] `K3-M` uses three-run means of 10.7037 W for guarded 20-MHz replay (main text, Section IV-C) and 14.8628 W for receiver-only 40-MHz replay (main text, Table IV). `K3-L` and `K3-H` are assumed deployment scenarios with $\lceil F/40 \rceil$ boards at 8.5 and 17 W each. The low assumption falls below measured 40-MHz test idle input (8.92–9.08 W).

[b] Xeon 6 package readings are 19.9 W idle and 29.4 W for one 40-MHz cell. For $n$ whole 40-MHz cells we model $19.9\lceil n/5 \rceil + 9.5n$ W (67.4 W for five, 866.7 W for 64). Xeon 6530 uses a 75-W single-socket budget and projects 240 W for two sockets at 640 MHz.

[c] Only the 100-MHz P3a/P3b points use direct RAPL readings (3.5 GHz, automatic uncore). For pools above 200 MHz, each full 200-MHz node costs 41.6/41.0 W. Assumed residual costs for 40, 80 and 160 MHz are 30.7/39.2, 30.7/39.2 and 41.3/39.2 W, respectively. The P3a pool assigns more power to a residual 40-MHz node than the standalone scenario. These discrete assumptions provide no measured partial-load curve.

[d] With a private CUDA MPS instance, batches of 1, 8, 16, 32, 48 and 64 ready cells cover 40, 320, 640, 1,280, 1,920 and 2,560 MHz. Loaded card readings in that order were 76.55, 102.06, 124.93, 163.91, 166.95 and 175.59 W by external polling. At $B = 64$, the NVIDIA Management Library (NVML) gave 180.36 W and the cumulative energy counter gave 202.78 W. With the 50-W host budget that last value gives 252.8 W or 0.099 W/MHz. P4a adds this budget to P4b. The 100- and 200-MHz entries interpolate between 40 and 320 MHz. [e] The IQ-9075 point is a 100-MHz estimate with the HMX matrix units idle [2, slide 7].

## From one receiver to a pool of cells

At 64 cells on 13 nodes, the Xeon 6 idle cost is 4.0 W per cell. With dual offload, pooling cuts projected power from 39.2 to 8.3 W per cell. T6 compares single-input single-output (SISO) and multiple-input multiple-output (MIMO) reception for one 40-MHz cell. K3 and GPU cells use 16-point quadrature amplitude modulation (16QAM).

The Chengdu estimate [2, slide 7] divides thermal design power by an assumed count of 100-MHz distributed units (DUs). Xeon Gold 6433N with first-generation vRAN Boost (VRB1) gives $205/4 = 51.25$ W per DU. EPYC 8534P with the AMD T2 card gives $200/8 = 25$ W. The same slide estimates 25 W for IQ-9075 and 15 W for K3 with external decoding. The deployed systems [7, Sec. 4] reserved system cores and ran three Intel and seven AMD DUs. K3's measured 14.86 W covers 40 MHz with on-board decoding.

**Panel A. Four-Core x86 40-MHz Receiver (106 PRB, $Z = 224$, SISO $14 \times 2$K/$C = 4$, MIMO $56 \times 2$K/$C = 8$) and 64-Cell Projections**

| **Platform (Mode)** | **SISO $p50$ ($\mu$s)** | **SISO $p99$ ($\mu$s)** | **$4 \times 4$ MIMO $p50$** | **$4 \times 4$ MIMO $p99$** | **Cells/node** | **Nodes for 64 cells** | **Total W (W/cell)** |
|---|---|---|---|---|---|---|---|
| Core i5-14400F (4C AVX2) | 118.2 | 149.8 | 452.1 | 502.6 | 3 | 22 | 1,980 (30.9) |
| Zen 4 7960X (4C AVX-512) | **97.2** | **127.1** | **207.5** | 281.5 | 6 | 11 | 2,053 (32.1) |
| 2×Xeon 6530 (4C FP16, 64C 2S) | 165.1 | 174.6 | 332.5 | 340.0 | 16 | 4 | 960 (15.0) |
| **Xeon 6 (4C FP16, 20C 1S)** | 125.5 | 137.6 | 254.0 | **277.2** | 5 | 13 | **866.7 (13.54)** |

**Panel B. K3 Fixed-LLR Scenarios and RTX 5090 (106 PRB, 16QAM, $C = 4$, $Z = 384$, $I = 5$)**

| **Platform & Interval** | **Batch $B$** | **$p50$ ($\mu$s)** | **$p99$ ($\mu$s)** | **Card / chip W** | **Host / Board** | **Card-Only W/Cell** | **Modeled W/Cell** |
|---|---|---|---|---|---|---|---|
| SpacemiT K3 (Overlap replay)[a] | 1 | 428.7 | 449.0 | 6.5 / 15.0 (est.) | +2.0 W/board | – | **8.50** / 17.00 |
| SpacemiT K3 (Serial slot)[a] | 1 | 539.5 | 573.2 | – | – | – | – |
| RTX 5090 (Ready batch, MPS)[b] | 1 / 8 | 159.0/179.1 | 169.4/182.4 | 76.55/102.06 | +50.0 W host | 76.55/12.76 | 126.55/19.01 |
| **RTX 5090 (Crossover grid)**[b] | **16 / 32** | 193.7/234.4 | 200.8/239.8 | 124.93/163.91 | +50.0 W host | 7.81/5.12 | **10.93/6.68** |
| RTX 5090 (Intermediate points)[b] | 39 / 42 | 248.2/258.1 | 259.0/265.1 | 178.65/181.77 | +50.0 W host | 4.58/4.33 | 5.86/5.52 |
| **RTX 5090 (Card polling)**[b] | 48 / **64** | 351.9/395.8 | 360.5/404.3 | 166.95/175.59 | +50.0 W host | 3.48/2.74 | 4.52/**3.52** |
| RTX 5090 (Card energy counter)[b] | 64 | – | – | 202.78 | +50.0 W host | 3.17 | **3.95** |

**Panel C. Connected 40-MHz SpacemiT K3 Replay With Metered DC Supply Input (3 Runs × 12,500 Steps/Mode, 5×K3-X100 + 5×K3-A100)**

| **Receiver Mode** | **Cells** | **$p50$ ($\mu$s)** | **$p99$ ($\mu$s)** | **Metered DC (W)** | **W/MHz** | **Steps $> 500$ $\mu$s** | **Timing Endpoint** |
|---|---|---|---|---|---|---|---|
| Connected serial | 1 | 615.1–616.2 | 636.0–637.8 | 14.17–14.28 | 0.354–0.357 | 37,500/37,500 | Same payload (excl. check) |
| Connected pipeline, unpaced | 1 | 431.8–436.5 | 452.0–456.8 | 15.25–15.27 | 0.381–0.382 | 1/37,500 | Step start (excl. check) |
| **Connected pipeline, paced** (500 $\mu$s)[c] | 1 | 434.7–437.4 | **446.5–455.8** | **14.84–14.92** | **0.371–0.373** | **0/37,500** | Current release (incl. check) |

[a] Panel B replays precomputed grids and fixed log-likelihood ratios (LLRs). The low and high assumptions pair 6.5 and 15 W with a 2 W board overhead. [b] The GPU timer uses a private Multi-Process Service instance without hardware partitioning. Timing starts when all $B$ requests are ready and excludes assembly. At $B = 64$ NVML reports 180.36 W. [c] Panel C connects the stages. Four X100 cores run 14 FFTs on inverse-transform samples, then one extracts 1,272 subcarriers across 12 symbols and demaps. Four A100 cores decode in TCM, while a fifth coordinates. Each 4+1 label counts cores. Checks include CRC-24A and byte comparison across three synthetic test vectors. Idle draw was 8.92–9.08 W and paced input averaged 14.86 W (0.372 W/MHz, no +2 W). The output clock starts at the current release. Since its payload entered one slot earlier, excluding the initial output per run leaves $3 \times 12{,}499 = 37{,}497$ payloads with $p99$ of 946.5–955.8 $\mu$s from their own release.

After 200 warmups, we rotated the three original modes. Eight follow-up tests varied memory placement over 2,000 steps each, with no CRC or byte errors. Times below are median/$p99$ in $\mu$s.

Every step in dynamic random-access memory (DRAM) exceeded 500 $\mu$s. With unpaced overlap and portable decoding, scalar and vector FFTs gave 900.50/919.71 and 898.04/917.17. Native DRAM decoding with vector FFT gave 724.42/748.92.

With unpaced TCM overlap, 12 scalar steps (484.46/495.38) and no vector steps (433.58/454.88) exceeded 500 $\mu$s. FFT medians were 411.79 and 111.71. Every serial vector step exceeded the budget (612.75/634.50). Only paced runs include verification. With paced overlap all vector steps met the deadline in TCM (437.79/446.50). In DRAM, all missed as backlog grew.

# Section S-C K3 Decoding, Inference and Shared Execution

## Decoder schedules and lifting sizes (T2)

Table S4 compares two decoder schedules. Flooding updates messages after a complete sweep, whereas layered decoding uses each update immediately. We ran the OAI decoder on one 1.80-GHz K3-A100 core using BG1 with $Z = 384$, rate $1/3$ and quadrature phase-shift keying (QPSK) at $E_b/N_0 = 6$ dB. After two warmup bursts, each implementation correctly decoded all 240 blocks in 30 bursts of eight. Table S11 gives the full-sample medians.

The flooding counter omits the first check-node sweep. Matching actual work leaves 217 pairs with four sweeps each. Median time fell from 1,325.79 to 379.08 $\mu$s (3.50×). The other 23 blocks needed five flooding sweeps and four layered sweeps.

**Table S4.** BG1 LDPC decoding on two K3 boards. Tongji O-RAN Alliance OpenLab (in preparation) tested a decoder based on the OAI RISC-V port. OpenXGLab at Beijing University of Posts and Telecommunications (BUPT) tested the Duranta branch of OAI.

**Panel A. Duranta Lifting Sweep (BG1, $I = 8$, 6 dB). Times per Code Block.**

| **Lifting Size $Z$** | **32** | **64** | **128** | **224** | **384** |
|---|---:|---:|---:|---:|---:|
| Flooding baseline ($\mu$s, Duranta branch) | 229.6 | 249.2 | 285.5 | 383.7 | 476.8 |
| Layered near-bank TCM ($\mu$s, 1-CB) | 96.6 | 99.1 | 101.5 | 146.6 | **264.2** |
| Multi-block vector packing ($\mu$s/CB amortized) | **39.9** (4-CB) | **71.1** (2-CB) | – | – | – |
| Baseline / layered time (1-CB / packed) | 2.38× / **5.75**× | 2.51× / 3.50× | **2.81**× | 2.62× | 1.80× |
| Vector packing speedup vs. 1-CB layered | 2.42× | 1.39× | – | – | – |

**Panel B. Decoder Comparison Across Two K3 Boards**

| **Validation Dimension & Metric** | **First K3 (modified OAI decoder)** | **Second K3 (Duranta branch)** |
|---|---:|---:|
| K3-A100 local probe / 384-B copy | 11.6 ns scalar near-bank probe | 43.9/96.1 ns heap vs. **23.9**/**25.6** ns TCM |
| $Z = 384$ one-block timings (baseline → layered TCM)[a] | 1,325.79 → 379.08 $\mu$s (3.50×, 4 sweeps) | 476.8 → **264.2** $\mu$s (ratio 1.80, $I = 8$) |
| $Z = 384$ K3-A100 (1.8 GHz) vs. K3-X100 (2.2 GHz) reversal[a] | 1,326 vs. 488.29 → 379.04 vs. 488.29 $\mu$s | 505.1 vs. 454.9 → **299.4** vs. 414.7 $\mu$s (**1.39**×) |
| $Z = 32$ 4-CB vector packing (1-CB → amortized $\mu$s/CB) | 250.99 → 59.78 $\mu$s/CB (4.20×) | 96.6 → **39.9** $\mu$s/CB (2.42×, 5.75× vs. flood) |
| 8-core K3-A100 throughput & scaling ($Z = 384$, $I = 5$) | 19,267 CB/s (**7.86**× scaling) | **29,457** CB/s (**7.89**× scaling, 33.9 $\mu$s/CB) |

[a] On the first K3, 217 pairs took four sweeps. The core comparison uses all 240 A100 observations and a fixed X100 flooding reference. On the second K3, the lifting sweep in panel A and the paired core test were separate. The ratio 476.8/264.2 compares implementations. Only 505.1/299.4 and 454.9/414.7 $\mu$s establish the core ranking on that board. At $Z = 384$, $I = 5$, one core on the first K3 took 405.35 $\mu$s. Its throughput test used 2,450 CB/s as the denominator. The 7.89× ratio on the second K3 implies 3,733 CB/s on one core.

## Operator timing and input preparation (T3)

Table S5 starts with a policy network for applications for distributed units (dApps). For a small language model (SLM), it separates matrix–vector products from *Other*, which covers rotary position embeddings (RoPE), normalization and attention. The remaining operators include low-rank adaptation (LoRA) of rank $r$ and depthwise convolution (DWConv).

K3 timings include activation packing. Intel AMX uses prepacked inputs. With $M$ output rows and inner dimension $K$, we tested AMX and K3 dot products in FP16 (`smt.vfwmadot`) and 8-bit integer (INT8) format (`smt.vmadot`).

BF16 is brain floating point and FP32 is 32-bit floating point. A resource element (RE) spans one subcarrier for one symbol.

**Table S5.** Execution times for the dApp, edge inference, MIMO and neural demapping by engine (T3, $\mu$s)

| **Partition** | **Platform / engine** | **dApp** <br> ($16 \to 32 \to 8$) | **SLM** $M = 1$ <br> (Matrix–vector) | **Other** <br> (RoPE, norm., attention) | **LoRA** $r = 8$ <br> ($K = 8$) | **DWConv** <br> ($3 \times 3$) | **4×4 MIMO** <br> ($K = 8$) | **8×8 MIMO** <br> ($K = 16$) | **64×16 MIMO** <br> ($K = 128$) | **Demapping** <br> (Compact / wide) |
|---|---|---:|---:|---:|---:|---:|---:|---:|---:|---:|
| **P1.** K3 CPU | K3-X100 (256b FP16) | **0.92** | 32.79 | 23.21 | 56.12 | 13.62 | 112.0 | 367.9 | 6,385.6 | – |
| **P2.** x86 CPU | 2×Xeon 6530 (AVX512-FP16) | 1.01 | 5.22 | 5.59 | 12.00 | 2.98 | 36.7 | 122.8 | 1,924.9 | 45.0/489.7 |
| | **Xeon 6 (AVX512-FP16)** | 0.70 | **3.33** | **4.47** | **8.31** | **2.42** | **16.6** | **57.5** | 868.6 | **23.2**/227.7 |
| **P1.** Wide+TCM | **K3-A100 (RVV + TCM)** | 2.92 | 15.21[a] | **8.58** | 40.58 | 12.29 | 118.4[b] | 422.3[b] | 6,267[b] | 140.6/1,452.8[c] |
| | K3-A100 (IME-2 + pack/layout) | – | – | n/a | – | n/a | – | – | – | 882.1/3,359.5[c] |
| **P2.** 2D Matrix | 2×Xeon 6530 (AMX-BF16)[d] | 0.81 | 5.55 | n/a | 16.32 | n/a | 45.7 | 113.1 | 295.1 | 40.5/159.9 |
| | **Xeon 6 (AMX-FP16)** | **0.65** | 4.50 | n/a | 12.67 | n/a | 23.7 | 60.3 | **235.7**[e] | 29.1/**120.4** |
| **P4.** GPU | RTX 5090 ($B = 1$ Graph / Sync) | 6.15/18.40 | 6.81/20.37 | 18.80/26.40 | 6.16/12.89 | 4.74/13.12 | – | – | – | – |
| | **RTX 5090 (**$B = 16$**–**$64$ **Tensor Cores)** | – | **0.071**[f] | – | – | – | **0.90** | **0.90** | – | – / **2.56** |

[a] 1-core K3-A100, 4 disjoint TCM pairs reach 3.76 $\mu$s on SLM $M = 1$. [b] K3 MIMO scales measured 512-RE tiles to a 39,312-RE 100-MHz grid. Widening BF16 on K3-A100 takes 3.03×–3.31× as long (358.3/1,353/20,753 $\mu$s). Xeon 6 1D widening BF16 takes 3.12×–3.77× as long on MIMO (51.8/212/3,275 $\mu$s, vs. 3.40× raw register throughput). [c] The two K3 neural entries compare 1,024 resource elements (REs) with FP32 accumulation on one 1.80-GHz core, including IME-2 packing and output conversion. Xeon neural entries use 7,200 REs. A separate K3 native FP16 compute benchmark reuses a 640-RE buffer for 7,200 equivalent REs (149.5/1,659.0 $\mu$s). [d] The 2×Xeon 6530 row uses `AMX-BF16` at 2.10 GHz. Separate `AMX-INT8` tests took 45.3/81.7/222.7 $\mu$s for MIMO and 37.6/141.5 $\mu$s for demapping. [e] Xeon 6 `AMX-COMPLEX` further drops $64 \times 16$ MIMO to 200.7 $\mu$s (4.33× vs. AVX512-FP16). [f] Batched GPU entries are amortized per stream. The $B = 1$ pair separates graph time from synchronized round-trip time. VRB2 exposes no programmable AI interface. Here n/a identifies operators that do not map directly to the evaluated matrix interfaces.

The compact and wide networks have layer widths $8 \to 32 \to 8$ and $16 \to 64 \to 64 \to 8$. The 1,024-RE test compares IME-2 against RVV with FP32 accumulation (`vfwmacc.vf`). A separate native FP16 kernel (`vfmacc`) accumulates eight outputs in parallel. It reuses a 640-RE TCM buffer for eleven tiles and a 160-RE tail. Precision, loops and transfers all change, so these 7,200 equivalent REs measure local reuse and cannot be extrapolated from the first test.

**From demapping to decoding (T4).** We tested 800 CBs on the GPU at each signal-to-noise ratio (SNR) from 16.5 to 21 dB. We used 256QAM with Rapp and Saleh amplifier impairments and Rician fading (linear factor 12, or 10.79 dB). We interpolated log block error rate (BLER) against SNR. For Max-Log, BLER fell from 0.3875 (310/800) at 19.5 dB to 0.0150 (12/800) at 20.0 dB, crossing 0.1 at 19.708 dB.

At 17.5 dB, wide INT8 failed on 743 of 800 blocks and wide FP16 on 35. Wide FP16 reached BLER 0.1 at 17.365 dB by interpolation between 0.93375 (747/800) at 17.0 dB and 0.04375 (35/800) at 17.5 dB, a 2.34-dB gain. With zero errors in 800 independent trials, the one-sided 95% binomial upper bound is $3.74 \times 10^{-3}$.

K3 replay used 400 paired BG1 blocks per point ($Z = 384$, CRC-24A and syndrome early stopping). Wide FP16 cut errors from 274 (Max-Log) to zero at 18.5 dB and median FEC time by 405.0 $\mu$s at 19.5 dB (main Table V). In a separate 19.5-dB test, the polynomial Gaussian error linear unit (GeLU) avoided table gathers. It and the exact version using the complementary error function (`erfc`) each gave zero errors in 400 blocks.

## Counting useful decisions in 20-MHz replay (T7)

Experiment C issues one request per slot. A result earns credit only if it reaches the consumer on time, within its lifetime and with the expected sequence tag. The consumer logs whether it would act. No command reaches a live radio.

In Table S6, core 15 coordinates FEC workers on cores 8 and 10. They cycle through 32 test vectors, each with fourteen 1,024-point FFTs and 7,200 data REs. After 80 warmups, each policy in a tier sees the same pseudorandom integer input ages from 0 to 180 $\mu$s.

The RVV FP16 dApp network maps $16 \rightarrow 32 \rightarrow 8$ features through a rectified hidden layer across 128 contexts ($128(16 \times 32 + 32 \times 8) = 98{,}304$ multiply-accumulates per call). Micro, Light, Medium and Heavy repeat this call 1, 5, 12 and 32 times on the same buffers.

The guard sets the latest finish. Unguarded runs every request. Static Guard adds 8 $\mu$s to the longest warmup time and checks against 465 $\mu$s. Dynamic Admission budgets inference time, release and a 6 $\mu$s margin before 485 $\mu$s. The latest call duration receives weight $1/8$ during warmup, then $1/2$ for increases and $1/32$ for decreases. The release estimate starts at 2 $\mu$s and moves halfway toward larger observations.

The dual-check runtime predicts input age before dispatch and checks it against the time to live (TTL) again at delivery. On the sequentially accessed buffer, the producer marks the result ready. The consumer atomically acquires the buffer and checks the sequence tag before release.

**Table S6.** Experiment C. (a) Initial comparison. Each configuration runs 2,000 scheduled 500-$\mu$s slots. The 20-MHz SISO receiver uses 50 PRBs, QPSK, BG1, $Z = 224$, $C = 2$ and five sweeps. Input TTL is 550 $\mu$s.

| Tier | Policy | PHY $p50/p99$ ($\mu$s) | Misses (run) | Admitted | Valid on time | Stale applied | Stale dropped | Flags / crossings | dApp $p50$ ($\mu$s) | Control $p50$ (ns) |
|---|---|---:|---:|---:|---:|---:|---:|---:|---:|---:|
| None | PHY-only | 436.6/465.5 | 0 (0) | 0 | 0 | 0 | 0 | 0/0 | – | 42 |
| Micro | Unguarded | 438.2/468.4 | 1 (1) | 2,000 | 1,181 | 818 | 0 | 3/10 | 2.83 | 249 |
| Micro | Static Guard | 441.6/472.2 | 0 (0) | 1,750 | 1,012 | 738 | 0 | 0/0 | 2.79 | 249 |
| Micro | Dynamic Admission | 438.1/466.5 | 0 (0) | 1,999 | 1,190 | 809 | 0 | 0/0 | 2.79 | 208 |
| Micro | Dual-Check (TCM) | 436.4/465.7 | 2 (1) | 1,196 | 1,192 | 0 | 795 | 0/0 | 2.83 | 208 |
| Micro | Dual-Check (DRAM) | 438.7/468.0 | 1 (1) | 1,164 | 1,161 | 0 | 823 | 0/0 | 3.46 | 249 |
| Light | Unguarded | 441.7/472.5 | 3 (2) | 2,000 | 1,005 | 994 | 0 | 4/32 | 13.67 | 209 |
| Light | Static Guard | 440.5/479.8 | 1 (1) | 1,399 | 740 | 659 | 0 | 0/0 | 13.67 | 208 |
| Light | Dynamic Admission | 438.7/472.1 | 3 (2) | 1,795 | 971 | 824 | 0 | 0/0 | 13.67 | 208 |
| Light | Dual-Check (TCM) | 441.3/474.9 | 2 (1) | 949 | 948 | 0 | 824 | 0/0 | 13.67 | 208 |
| Light | Dual-Check (DRAM) | 438.3/467.5 | 1 (1) | 1,023 | 1,019 | 0 | 916 | 0/0 | 15.79 | 208 |
| Medium | Unguarded | 432.5/469.9 | 5 (3) | 2,000 | 889 | 1,100 | 0 | 50/256 | 32.63 | 250 |
| Medium | Static Guard | 433.7/474.3 | 5 (2) | 0 | 0 | 0 | 0 | 0/0 | – | 166 |
| Medium | Dynamic Admission | 438.4/473.4 | 2 (1) | 1,724 | 756 | 968 | 0 | 0/0 | 32.63 | 208 |
| Medium | Dual-Check (TCM) | 437.4/471.8 | 5 (3) | 752 | 751 | 0 | 976 | 0/0 | 32.71 | 167 |
| Medium | Dual-Check (DRAM) | 433.4/467.0 | 4 (3) | 751 | 748 | 0 | 948 | 0/0 | 37.13 | 167 |
| Heavy | Unguarded | 29,586.0/58,070.1 | 1,998 (1,998) | 2,000 | 0 | 2,000 | 0 | 2,000/2,000 | 86.83 | 291 |
| Heavy | Static Guard | 440.1/482.7 | 7 (3) | 0 | 0 | 0 | 0 | 0/0 | – | 125 |
| Heavy | Dynamic Admission | 439.1/488.6 | 10 (2) | 0 | 0 | 0 | 0 | 0/0 | – | 125 |
| Heavy | Dual-Check (TCM) | 438.5/472.4 | 5 (3) | 0 | 0 | 0 | 0 | 0/0 | – | 167 |
| Heavy | Dual-Check (DRAM) | 442.6/476.5 | 4 (2) | 0 | 0 | 0 | 0 | 0/0 | – | 208 |

All admitted calls completed. Parentheses give the longest run of misses. Control times cover parts of admission and release. On the sequentially accessed buffer, Dual-Check flags count failed ownership or sequence checks. Other flags count dApp overruns past the slot. Crossings count finishes past the guard.

## Separating drops before and after execution

In the unguarded Medium run, $2{,}000 - 889 - 1{,}100 = 11$ results were fresh but received no credit. The original counters do not show why. Three repeats produced 6, 7 and 6 such results. All arrived late after dApp overruns.

In Medium TCM, just $752 - 751 = 1$ completion lacked credit. At most one of the 976 age drops occurred at delivery, leaving 975–976 before dispatch.

The metered follow-up counted the two kinds of drop separately. We rotated five policies through three 16,000-slot rounds (24 s per policy). After a guard failure each dynamic policy moved elevated estimates $1/32$ toward warmup. We trimmed one second per end from each power window. The meter returned 3,682 CRC-8 verified reports including idle.

**Table S6(b). Metered Medium.** 48,000 slots per policy at 20 MHz and 550 $\mu$s TTL. Each active arm had 48,000 requests.

| Policy | PHY misses | Ran | Valid | Applied expired | Dropped before run | Dropped at delivery | Flags / crossings | AI time (ms) | Waste (%) | Mean DC (W) |
|---|---:|---:|---:|---:|---:|---:|---:|---:|---:|---:|
| PHY-only | 46 | 0 | 0 | 0 | 0 | 0 | 0/0 | 0 | – | 10.67 |
| Dynamic Admission | 80 | 29,584 | 13,083 | 16,496 | 0 | 0 | 30/511 | 980.8 | 55.93 | 10.65 |
| TTL at delivery | 195 | 41,766 | 19,033 | 0 | 0 | 22,732 | 0/0 | 1,364.6 | 54.43 | 10.82 |
| Dual-Check (TCM) | 107 | 16,814 | 16,757 | 0 | 21,953 | 57 | 0/0 | 550.7 | 0.34 | 10.78 |
| Dual-Check (DRAM) | 95 | 13,691 | 13,616 | 0 | 18,689 | 75 | 0/0 | 510.6 | 0.55 | 10.73 |

Six fresh results earned no credit, five under Dynamic Admission and one under TTL at delivery. All 30 Dynamic Admission flags and 511 crossings occurred in the first metered round. This policy had none in the original 2,000-slot Medium run. Waste is uncredited inference time divided by total inference time. TTL at delivery and Dual-Check TCM wasted 742.751 and 1.874 ms. The 2.48 ratio compares *total* times.

**Table S6(c).** Metered Medium results by round.

| Policy | Valid in rounds 1, 2, 3 | PHY misses in rounds 1, 2, 3 | Mean DC range (W) |
|---|---:|---:|---:|
| TTL at delivery | 6,331 / 6,270 / 6,432 | 156 / 19 / 20 | 10.67–10.91 |
| Dual-Check TCM | 5,813 / 5,378 / 5,566 | 64 / 16 / 27 | 10.63–10.86 (mean 10.7846) |
| Dual-Check DRAM | 3,159 / 4,959 / 5,498 | 44 / 24 / 27 | 10.61–10.93 |

**Age check before dispatch.** In five Medium runs of 2,000 slots per policy, we disabled estimate recovery and atomic ownership checks. Both policies checked input age at delivery in TCM. To isolate the effect of early rejection, we enabled the pre-dispatch check only for policy 5. With policy 4, 120.820 of 215.000 ms went to unusable results (56.20%). Because policy 5 could reject a request before running it, only 0.445 of 96.479 ms was wasted (0.46%). The two policies delivered 2,880 and 2,927 valid results, respectively. Only 45 and 60 calls ran in the fifth round, which therefore contributes little to the pooled time. Across policies, PHY misses ranged from 1 to 17 per run (PHY alone 2–10).

We then varied lifetime and input age separately. At a 600 $\mu$s lifetime only 47 calls ran when filtering at delivery alone.

| AI time wasted (%) | TTL ($\mu$s) at maximum age 180 $\mu$s | | | | | Maximum age ($\mu$s) at TTL 550 $\mu$s | | |
|---|---|---|---|---|---|---|---|---|
| | 450 | 500 | 550 | 600 | 650 | 120 | 180 | 240 |
| TTL at delivery | 100 | 82.12 | 58.70 | 22.95 | 0.17 | 33.78 | 53.65 | 67.31 |
| Dual-Check TCM | No calls | 0.95 | 0.77 | 0.23 | 0 | 0.23 | 0.54 | 0 |

The original 42,000 slots and the 240,000 metered slots had no decoding errors. The eight original dual-check arms recorded 24 PHY misses in 16,000 slots.

### OAI radio simulation

OAI's radio-frequency simulator (RFsimulator) connected local and remote user equipment at modulation and coding scheme 9. Separate worker pools reduced uplink load from 1.73 to 1.41 equivalent cores at comparable throughput.

## Section S-D Register-Transfer Level (RTL) Tests and Scaling Limits

We simulated the Parallel Ultra Low Power project's Ara vector processor with Verilator 5.047, Clang 18.1.8 and Bender 0.31.0. In Table S7, 2048b/16L denotes a $V = 2048$-bit register (VLEN) and 16 lanes. Together the lanes transfer $D = 1024$ bits per cycle, so each register takes $V/D = 2$ transfers, or beats.

The Gaussian error linear unit (GeLU) test compares a polynomial with a table lookup (gather). The complex dot product compares a contiguous structure of arrays (SoA) with an interleaved array of structures (AoS). The transfer test times four round trips through the 32-register vector register file (VRF). FFT labels give decimation in frequency (DIF) or time (DIT) and the transform length.

**Table S7.** Ara RVV 1.0 cycles. MatMul64 is a $64 \times 64$ product. The nine programs across seven configurations give 44 passes, 16 failures and three timeouts.

| Config (VLEN/Lanes) | Beats ($V/D$) | FP32 MatMul64 (cyc) | Frac. of Peak (%) | FP16 GeLU Poly / Gather (4 runs) | FP32 cmat_dot SoA / AoS (4 runs) | LDPC BG1 (s64, s307 / Gather, 4 runs) | VRF 32-Reg Mean (cyc) | FFT256 DIF/DIT |
|---|---|---|---|---|---|---|---|---|
| 512b / 8L | 1 | 95,831 | 17.10 | 5,556 / 6,441 (1.16×)[†] | 5,005 / 33,379 (6.7×) | Mem only ($256 < 384$) | 139.50 | Fail |
| 1024b / 8L | 2 | 48,326 | 33.90 | 2,982 / 6,415 (2.15×) | 3,090 / 31,748 (10.3×) | Timeout (exit code 124) | 259.50 | Fail |
| 1024b / 16L | 1 | 48,313 | 16.96 | 2,862 / 6,415 (2.24×) | 2,541 / 31,685 (12.5×) | 104, 242 / 2,379 | 139.50 | Fail |
| 2048b / 8L | 4 | 27,835 | 58.86 | 1,873 / 6,396[*] | 2,462 / 31,008 (12.6×) | Timeout (exit code 124) | 483.25 | Fail |
| **2048b / 16L** | **2** | **24,022** | **34.10** | **1,593 / 6,385 (4.01×)** | **1,571 / 30,928 (19.7×)** | **102, 240 / 2,379** | **251.25** | Fail |
| 4096b / 16L | 4 | 25,299 | 32.38 | 1,035 / 6,311 (6.10×) | 1,253 / 30,532 (24.4×) | 95, 233 / 2,369 | 538.25 | 36,566/39,619 |
| 4096b / 8L | 8 | 27,932 | 58.66 | 1,717 / 6,311[*] | 2,298 / 30,772 (13.4×) | Timeout (exit code 124) | 979.50 | 36,545/39,597 |

[†] FP16 subkernel passed, but FP32 gather failed. [*] One FP16 gather mismatch. Diagnostic timing only. Excluded from verified speedup comparisons.

We repeated GeLU ($n = 256$), complex dot products ($n = 512$) and shifts by 64 and 307 positions four times. The 512-bit LDPC test covers memory only. P, F and T denote pass, failure and timeout.

| Program ($V$/lanes) | 512/8 | 1024/8 | 1024/16 | 2048/8 | 2048/16 | 4096/16 | 4096/8 | Pass / non-pass |
|---|---|---|---|---|---|---|---|---|
| Hello | P | P | P | P | P | P | P | 7 / 0 |
| FP32 MatMul64 | P | P | P | P | P | P | P | 7 / 0 |
| FP16 MatMul64 | F | F | F | F | F | F | F | 0 / 7 |
| VRF save/restore | P | P | P | P | P | P | P | 7 / 0 |
| FP32 complex dot | P | P | P | P | P | P | P | 7 / 0 |
| FFT64 | F | P | P | P | P | P | P | 6 / 1 |
| FFT256 | F | F | F | F | F | P | P | 2 / 5 |
| LDPC BG1 v2 | P | T | P | T | P | P | T | 4 / 3 |
| GeLU gather | F[†] | P | P | F[*] | P | P | F[*] | 4 / 3 |
| Total | | | | | | | | **44 / 19** |

A star or dagger in Table S7 flags a failed check even when one subkernel passed. For 16 lanes, moving from 1024 to 4096 bits sped up polynomial FP16 GeLU by 2.77× and changed gather time by less than 2%. The matrix multiply took 5.3% more cycles at 4096 than at 2048 bits.

The Ara simulation archive includes baseline builds, failed runs, diagnostics and instruction and latency tests. All 185 files, including the four recovered files, matched the 256-bit Secure Hash Algorithm (SHA-256) manifest. The 16 synthesis logs are separate. The public repository contains selected scripts, patches and results.

### What the synthesis estimates include

Table S8 compares instructions with software at 2048 bits and 16 lanes. The `Zvbc` test covers only carry-less multiplication for CRC. The 16 synthesis runs used `sv2v`, Yosys 0.9 and ABC logic mapping (`strash`, `dch`, `map -D 500`, `topo`, `stime`).

Each variant uses two libraries. ASAP7 combines five OpenROAD nonlinear delay libraries with 202 cells at regular threshold voltage (RVT) and a typical process corner (TT). The second library is Nangate45. The unextended reference disables `EnableVCROT`. The legacy lane enables rotation. Both halves of the carry-less multiplier use exclusive-or trees.

Table S9 covers lane logic before placement. Each lane has 1,232 sequential cells. The standalone arithmetic and logic unit (`simd_alu`) is combinational. The estimates exclude VRF memory and `fpnew_top`, a floating-point block Yosys rejected on an empty generated branch. ABC omits routing and power. Timing constraints can reduce mapped area, as for `vfcmac`.

In ASAP7 the parser misses 775.03 $\mu m^2$ of combinational cells in the base lane and 1,115.76 $\mu m^2$ with all four extensions. Complete Yosys totals give combined area increases of 30.75% in ASAP7 and 21.67% in Nangate45. These costs cannot predict individual speedups.

## Layout, arithmetic and memory latency

Table S8 compares each instruction with both strided and contiguous software. The contiguous baseline isolates the remaining arithmetic gain. For complex multiply-accumulate, `vcmac.vv` uses 16-bit fixed-point values (Q15) and `vfcmac.vv` uses FP16.

The rotation test compares `vcrot.vx` with indexed reads (`vrgather`) and shifts (`vslide`). The CRC test uses the low and high halves of a carry-less product, supplied by `vclmul` and `vclmulh`.

**Table S8.** Simulated cycle gains and mapped lane area for 2048-bit registers and 16 lanes. Area excludes register storage and the floating-point block. Values in the last column are relative to the unextended lane.

| Instruction | Workload | RTL cycles against software RVV | Sequential cells | Area change (7 nm / 45 nm) |
| --- | --- | --- | --- | --- |
| `vcmac.vv` (Q15) | 512-subcarrier MIMO (4 runs) | 642 vs. 1,264 SoA (1.97×), vs. 30,947 AoS (48.20×), 0 mismatches | 1,232 (unchanged) | +13.99% / +16.31% (`lane_compute`) |
| `vfcmac.vv` (FP16) | 512-subcarrier MIMO and rotary embeddings in a large language model (2 runs) | 4,728/4,681 vs. 13,941/13,928 AoS (2.95×–2.98×), 11.2×/12.5× slower than SoA (422/374) | 1,232 (unchanged) | −0.66% / −1.88% (ABC `-D 500` trade-off) |
| `vcrot.vx` (rotate) | BG1 $Z = 384$ LDPC (5 shifts, 2 runs) | 162–438 vs. 4,741–4,757 `vrgather` (10.8×–29.3×), trails same-build `vslide` (95–233) | 1,232 (unchanged) | +4.17% / +1.18% (`base_with_rot` vs. base) |
| `vclmul`/`vclmulh` (tested `Zvbc`) | CRC-24A per New Radio specification 38.212 (1 / 4 KiB) | 4 KiB, 2,188 (0.534 cycles/byte) vs. 18,023 RVV (8.24×) & 81,984 table (37.47×), 1 KiB, 1,973 vs. 5,802 / 20,554 | 1,232 lane, 0 in `simd_alu` | +2.41% / +9.37% lane (+93.68% / +66.25% `simd_alu`) |
| **Combined (`all_ext4_full`)** | Synthesized lane logic | All 4 extensions (`vcmac`, `vfcmac`, `vcrot`, tested `Zvbc` `vclmul+vclmulh`) | 1,232 (unchanged) | +30.75% (12,223 $\mu m^2$) / +21.67% (148,545 $\mu m^2$) |

The two FP16 complex kernels in Table S8 took 11.20 and 12.52 times as long as the corresponding contiguous implementations. With all four extensions enabled, estimated lane delay changed by +12.67% in ASAP7 and −1.00% in Nangate45 (Table S9).

We added delays on the Advanced eXtensible Interface (AXI) bus to the 2048-bit, 16-lane build. The four VRF round trips at 100 added cycles took 94,971 cycles in total, or 11.87 $\mu$s per trip at an assumed 2 GHz.

| Added AXI cycles | Four VRF round trips | $64 \times 64$ matrix multiply | Q15 SoA | Q15 `vcmac.vv` | Speedup |
| --- | ---: | ---: | ---: | ---: | ---: |
| 0 | 1,005 | 24,022 | 1,264 | 642 | 1.97× |
| 10 | 10,374 | 32,494 | 6,414 | 5,849 | 1.10× |
| 40 | 38,571 | 82,190 | 22,856 | 21,649 | 1.06× |
| 100 | 94,971 | 191,510 | 55,916 | 53,269 | 1.05× |

Counts are cycles. The VRF test saves and restores all 32 registers. At 100 added cycles it takes 94.5× the original time, while the FP32 matrix test takes 7.97× as long.

Table S9 gives two area references. Base disables all extensions and +Rot enables rotation. Both totals include sequential storage and combinational logic. Matched logic counts only recognized cells.

**Table S9.** Mapped area and ABC delay before placement. ASAP7 uses the 7-nm RVT TT libraries. Both libraries use Yosys 0.9 and ABC `map -D 500`. The carry-less multiplier includes both halves.

| Library | Module / variant | Cells (sequential) | Total ($\mu m^2$) | Matched logic ($\mu m^2$) | Sequential ($\mu m^2$) | vs. Base (true) | vs. +Rot (legacy) | Delay (ps) |
| --- | --- | ---: | ---: | ---: | ---: | ---: | ---: | ---: |
| ASAP7 7 nm | `lane_compute_true_base` (0, 0, 0, 0) | 124,333 (1,232) | 9,348.23 | 8,106.17[a] | 467.03 | 0.00% | −4.00% | 4,409.0 |
| ASAP7 7 nm | `lane_compute_base_with_rot` (legacy) | 129,752 (1,232) | 9,737.72 | 8,496.41[a] | 467.03 | +4.17% | 0.00% | 4,413.7 |
| ASAP7 7 nm | `lane_compute_vcmac` | 142,944 (1,232) | 10,655.84 | 9,289.82[a] | 467.03 | +13.99% | +9.43% | 4,455.9 |
| ASAP7 7 nm | `lane_compute_vfcmac` | 123,979 (1,232) | 9,286.38 | 7,893.60[a] | 467.03 | −0.66% | −4.63% | 4,946.1 |
| ASAP7 7 nm | `lane_compute_vclmul_full` (+`VCLMULH`) | 123,707 (1,232) | 9,573.58 | 8,320.81[a] | 467.03 | +2.41% | −1.69% | 4,550.2 |
| ASAP7 7 nm | `lane_compute_allext4_full` (all 4) | 160,135 (1,232) | 12,223.10 | 10,640.31[a] | 467.03 | +30.75% | +25.52% | 4,967.6 |
| ASAP7 7 nm | `simd_alu_base` | 15,546 (0) | 1,092.39 | 987.50[a] | 0.00 | 0.00% | – | 5,831.3 |
| ASAP7 7 nm | `simd_alu_vclmul_full` (+`VCLMULH`) | 25,992 (0) | 2,115.75 | 1,996.73[a] | 0.00 | +93.68% | – | 6,169.0 |
| Nangate45 | `lane_compute_true_base` (0, 0, 0, 0) | 117,688 (1,232) | 122,091.07 | 115,536.83 | 6,554.24 | 0.00% | −1.17% | 7,686.1 |
| Nangate45 | `lane_compute_base_with_rot` (legacy) | 119,118 (1,232) | 123,531.20 | 116,976.96 | 6,554.24 | +1.18% | 0.00% | 7,045.2 |
| Nangate45 | `lane_compute_vcmac` | 136,814 (1,232) | 142,010.22 | 135,455.98 | 6,554.24 | +16.31% | +14.96% | 6,477.0 |
| Nangate45 | `lane_compute_vfcmac` | 113,756 (1,232) | 119,801.61 | 113,247.37 | 6,554.24 | −1.88% | −3.02% | 6,879.3 |
| Nangate45 | `lane_compute_vclmul_full` (+`VCLMULH`) | 127,769 (1,232) | 133,531.20 | 126,976.96 | 6,554.24 | +9.37% | +8.10% | 7,025.9 |
| Nangate45 | `lane_compute_allext4_full` (all 4) | 139,600 (1,232) | 148,545.31 | 141,991.07 | 6,554.24 | +21.67% | +20.25% | 7,609.4 |
| Nangate45 | `simd_alu_base` | 17,057 (0) | 16,714.91 | 16,714.91 | 0.00 | 0.00% | – | 10,166.7 |
| Nangate45 | `simd_alu_vclmul_full` (+`VCLMULH`) | 26,786 (0) | 27,788.75 | 27,788.75 | 0.00 | +66.25% | – | 11,811.6 |

[a] Unmatched ASAP7 combinational cells include 17,719 in the unextended baseline and 25,509 with all four extensions.
Total area includes unmatched cells. Nangate45 combinational and sequential subtotals agree with the total to rounding.

## When register width outgrows the datapath

We start with a row of K3 decoder messages at $Z = 384$. Because each message occupies one byte, the row contains 3,072 bits. It fills three 1024-bit registers exactly but leaves a quarter of two 2048-bit registers unused. We distinguish the register width $V$ in bits from the transfer rate $D$ in bits per cycle because each register may take several cycles to read.

The star in Fig. S2 marks the measured K3 operating point. To separate reception from inference, we model the radio path with $I$ decoder sweeps and the wide multilayer perceptron (MLP) demapper independently.

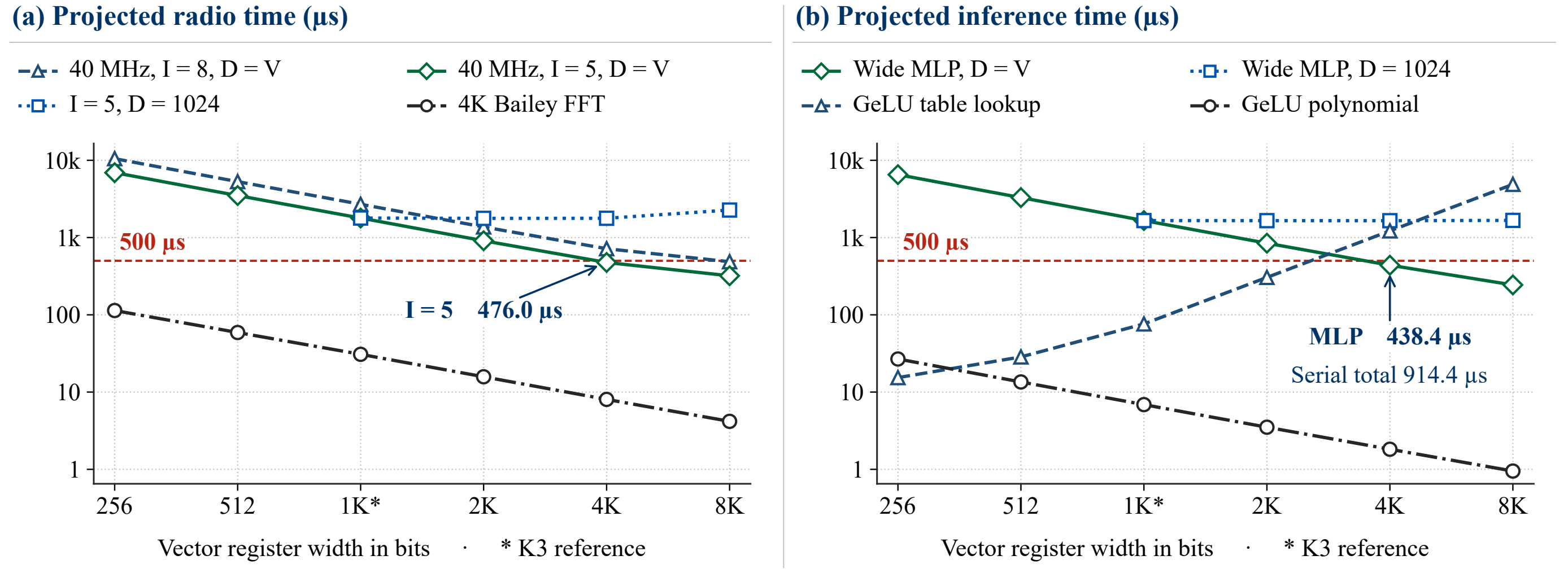



**Fig. S2.** Projected single-core time at 1.80 GHz over 256–8192 bits. The 1K reference is 1024 bits. Diamonds and squares distinguish proportional scaling ($D = V$) from a fixed datapath ($D = 1024$) for the five-sweep radio and wide inference paths. The 500-$\mu$s line is one slot. These curves are analytical estimates.

A row occupies $\lceil 8Z/V \rceil$ registers, each requiring $\lceil V/D \rceil$ transfers. We count every transfer because the datapath also moves the unused part of the last register in this model. The fraction of transferred bits that carry messages is

$$\rho = \frac{8Z}{D \lceil V/D \rceil \lceil 8Z/V \rceil}. \tag{S1}$$

At fixed $D = 1024$, widening the register from 1024 to 2048 or 4096 bits therefore reduces utilization $\rho$ from one to $3/4$. We scale only the vector part of single-block decoding because the fixed work is independent of useful throughput $\rho D$.

$$T_{\mathrm{LDPC}}(V, D) = T_{\mathrm{fixed}} + \frac{T_{\mathrm{vec,1K}}}{\rho \, D/1024}. \tag{S2}$$

At 1024 bits the fixed and vector parts take 49.00 and 593.66 $\mu$s, respectively, for a total of 642.66 $\mu$s. Maximum calibration error was 2.49%. Holding $D$ constant while widening the register thus raises projected time to 840.55 $\mu$s (+30.8%).

Individual shifts can still get faster. In the 16-lane Ara simulations the two shift kernels took 95 and 233 cycles, down from 104 and 242.

When both widths reach 4096 bits, projected time falls from 1,788.7 to 476.0 $\mu$s for 40-MHz reception with $I = 5$, and from 1,659.0 to 438.4 $\mu$s for wide demapping. Each fits one slot alone. Running both in sequence takes 914.4 $\mu$s.

A full-width load every cycle at frequency $f$ requires $Df/8$ bytes per second. At 1.80 GHz this means 921.6 GB/s per core alongside a 16-KiB VRF. The projection depends on sustaining that bandwidth at the assumed clock frequency.

A two-register cyclic extract for LDPC [2] could handle cross-register slides. We tested only a single-vector rotation, so the benefit of the extract remains unmeasured.

### Register ownership and clock assumptions

On the 2048-bit, 16-lane Ara build, four matrix–vector and GeLU fragments alternated with four PHY bursts. Saving all 32 registers cost 24,162 cycles for the sequence. Saving eight live registers took 22,939. Assigning `v0`–`v15` to the PHY and `v16`–`v31` to inference took 22,195 without spills.

With an assumed clock ratio of 1.1267, the time ratios for 40 and 100 added bus cycles (Table S8 and the delay test) are $(22{,}856/21{,}649)/1.1267 \approx 0.94$ and $(55{,}916/53{,}269)/1.1267 \approx 0.93$. A ratio below one favors the reference code.

## Section S-E Timing Boundaries and Workload Details

The last two rows of Table S10 use the unrounded percentiles behind Table S2.

**Table S10.** Request timing and deployment assumptions for the receiver comparisons in Section III of the main paper

| Test | Workload or comparison | Result and scope |
| --- | --- | --- |
| K3-A100 decoding | Four $Z = 32$ blocks, eight sweeps | The batch returned in 239.11 $\mu$s, or 59.78 $\mu$s per block. |
| GPU decoding | One $Z = 384$ block, 368 layer updates | About 133 $\mu$s including launch, transfers and synchronization. |
| GPU host budget | Polling, $B = 8$ and $B = 16$ ready cells | Break-even host power of 16.62–17.26 and 112.44–113.72 W, respectively (measured K3). |
| Xeon 6 FFT offload | Four runs of 180 requests per path | Package power rose by 8.26 W (Section S-B). |
| Xeon 6 verification | Sparse 100-MHz requests, warm and cold I/Q | Median gaps of 6.23 and 6.35 ms outside the timer. |
| *Xeon 6, second run. Reduction in $p99$ from a 2.0-GHz floor to a fixed 2.3 GHz, all times in $\mu$s.* | | |
| Warm input | $200.042 - 187.407$ | 12.635 |
| Cold input | $226.604 - 190.455$ | 36.149 |

### Local memory and arithmetic throughput

Table S11 distinguishes DMA bandwidth from arithmetic throughput. The register test varies the number of live accumulators.

**Table S11.** Local memory, decoder and operator measurements on K3 and Xeon 6

| Workload | Configuration | Measurement |
| --- | --- | --- |
| First K3, A100 | All 240 blocks. Original flooding, loads only, layered TCM | Medians of 1,325.96, 1,417.50 and 379.04 $\mu$s. Table S4 matches 217 pairs by sweep count. |
| TCM placement | Two 384-KiB banks per adjacent A100 pair | Scalar probe 11.6 ns. Eight-core reads reached about 122 GB/s in TCM and 29.9 GB/s in LPDDR5. |
| K3-X100 access | Eight cores tested against eight banks | Vector reads failed verification for all 64 core–bank pairs. |
| DMA transfer | 256 KiB per call, median bandwidth from submission to completion | 6.45 GB/s into TCM and 9.21 GB/s in reverse. Excludes host setup and checks. |
| Register pressure | K3-A100 native 1024-bit vector path, 24 then 48 live FP32 accumulators | 36.616 and 4.344 billion floating-point operations per second, an 8.43-fold drop. |
| Second K3, A100 | 384-byte copies, same alignment offsets | Near bank 23.9/25.6 ns, heap 43.9/96.1 ns. Remote banks took at least 1,252 ns. |
| K3 IME-2 | Register-resident inputs, one and eight cores | 736.9 billion and 4.87 trillion floating-point operations per second, respectively. |
| K3 packed inputs | $K = 4$–$128$, including activation packing and FP32 conversion | IME-2 took longer than RVV across the tested range (demapper timings in Table S5). |
| Xeon 6 AMX | Prepacked $M = N = 16$ | AMX led from $K = 4$. With other shapes, vectors led at $8 \times 8$ and $K = 16$. |

### Separate 20-MHz replays

Table S12 divides total inference time by the number of valid decisions. The numerator includes computation discarded at delivery. Requests rejected before execution incur no inference time. Table S6(b) lists both counts for the metered Medium replay.

**Table S12.** Guarded execution and decision costs on K3. Counts refer to a single policy over the stated window.

**Experiment B.** Initial test, 20,000 slots per mode. The last two columns use different end points.

| Mode | Fragments | Skipped | PHY $p99$ ($\mu$s) | PHY misses | Late after cleanup |
| --- | ---: | ---: | ---: | ---: | ---: |
| Receiver only | – | – | 468.42 | 68 | 68 |
| Guarded | 17,405 | 2,595 | 479.46 | 60 | 63 |

**Experiment B.** Separate metered test, three rounds of 20,000 slots per mode.

| Mode | Fragments | Guard crossings | CRC errors | PHY misses | Mean DC range (W) |
| --- | ---: | ---: | ---: | ---: | ---: |
| Receiver only | – | – | 0 | 64 | 10.65–10.66 |
| Guarded | 53,079 | 0 | 0 | 82 | 10.66–10.79 |

**Experiment C.** Metered Medium load, 48,000 slots per policy. Time per valid result uses the unrounded totals.

| Policy | AI time (ms) | Valid results | Valid/s | $\mu$s per valid result | PHY misses |
| --- | ---: | ---: | ---: | ---: | ---: |
| TTL at delivery | 1,364.566 | 19,033 | 793.0 | 71.7 | 195 |
| Dual-Check (TCM) | 550.691 | 16,757 | 698.2 | 32.9 | 107 |
| Dual-Check (DRAM) | 510.623 | 13,616 | 567.3 | 37.5 | 95 |

The first round accounted for 2,654 of the 3,141 extra valid decisions in TCM relative to DRAM (Section S-C).


\end{document}